\documentclass[preprint,12pt]{elsarticle}

\usepackage{amssymb}
\usepackage{amsmath}
\usepackage{bm}
\usepackage{graphicx}
\usepackage{subcaption}
\usepackage{caption}
\usepackage{booktabs}
\usepackage{tabularx}
\usepackage{makecell}
\usepackage{siunitx}
\usepackage[section]{placeins}
\usepackage{float}
\usepackage{xcolor}
\usepackage{tikz}
\usetikzlibrary{arrows.meta,positioning,fit,backgrounds,calc}
\usepackage[hidelinks]{hyperref}
\usepackage{xurl}

\journal{Energy}

\newcommand{\btheta}{\boldsymbol{\theta}}
\newcommand{\MHF}{\mathcal{M}_{\mathrm{HF}}}
\newcommand{\Mem}{\widehat{\mathcal{M}}}

\newcommand{\Rhat}{\widehat{R}}

\graphicspath{{./}{figs/}}

\begin{document}

\begin{frontmatter}

\title{Bayesian Inverse Uncertainty Quantification for Coupled 1D--3D Models of Advanced Nuclear Systems}

\author[uw]{Zikang Yao\corref{cor1}}
\author[uw]{Eugene Yee}
\author[uw]{Fue-Sang Lien}
\cortext[cor1]{Corresponding author. Email: z24yao@uwaterloo.ca}
\affiliation[uw]{
    organization={Department of Mechanical and Mechatronics Engineering, University of Waterloo},
    addressline={200 University Avenue West},
    city={Waterloo},
    postcode={N2L 3G1},
    state={Ontario},
    country={Canada}
}

\begin{abstract}
Predictive safety analysis of advanced nuclear reactors requires models that resolve the three-dimensional behaviour of key components within the response of the whole system. Coupling a system thermal-hydraulic (STH) code with computational fluid dynamics (CFD) provides such models, but a coupled transient takes weeks to compute. Bayesian inverse uncertainty quantification (IUQ), whose parameter estimates depend on how the components are represented, has therefore been applied to STH and CFD models only separately. We present the first Bayesian IUQ framework calibrated against two-way coupled STH--CFD transients and apply it to Flownex SE--OpenFOAM simulations of the fuel-pin simulator (FPS) of the NACIE-UP loop during a protected loss-of-flow transient. Design points drawn from the 1D posterior concentrate the coupled runs near the expected posterior, and a differentiable principal component--Gaussian process surrogate of the coupled trajectories allows Metropolis-adjusted microcanonical Langevin Monte Carlo sampling in about one minute. The framework requires $81$ training transients and five verification replays, nearly two orders of magnitude fewer than direct sampling. Resolving the FPS in three dimensions shifts the posterior means of the flow-coefficient and thermal-capacitance factors by $6.6$ and $4.7$ standard deviations of the 1D posterior: a narrow posterior under one model structure does not bound the effect of another. The coupled model reduces the mass-flow error by $44\%$, mainly during the flow coast-down, and the error of the withheld FPS outlet temperature by $15\%$. Coupled replays agree with the surrogate to within $0.14$~K and resolve sub-channel temperature differences of $37$--$120$~K, more than ten times those between the 5\% and 95\% posterior-quantile states.
\end{abstract}


\end{frontmatter}

\section{Introduction}
\label{sec:intro}

Nuclear power provides a large-scale source of dispatchable, low-emissions electricity for power systems facing growing demand~\cite{IEA2025Nuclear}. Radioactive decay continues to generate heat in the fuel after both a planned shutdown and an emergency reactor trip. In either case, plant safety depends in part on the ability to maintain adequate core cooling~\cite{IAEA2016SSR21}. A particularly demanding case arises when the event that initiates the trip also reduces the flow of coolant through the core. Some heavy-liquid-metal (HLM) reactor designs rely on natural circulation for passive decay heat removal. In these systems, buoyancy must sustain the coolant flow as the external driving force subsides.

During a protected loss of flow, the power generated in the fuel, the heat released by the solid structures and the coolant flow rate evolve on different time scales. In a wire-wrapped rod bundle cooled by lead--bismuth eutectic (LBE), the distribution of flow among the sub-channels and the mixing induced by the wires influence where the hottest coolant leaves the bundle~\cite{PUCCIARELLI2020110392}. Two outlet temperature fields can have the same bulk temperature yet differ substantially in their local maxima. The flow through the bundle also feeds back on the loop. The pressure loss across the bundle contributes to the total loop resistance, while the heat transferred to the coolant affects the density distribution that drives natural circulation~\cite{forgione2019posttest,pucciarelli2020coupled}. The representation of a single component can therefore affect the predicted local temperatures as well as the calculated flow and temperature histories used in system calibration.

One-dimensional (1D) system thermal-hydraulic (STH) codes such as RELAP5, TRACE and Flownex SE solve the mass, momentum and energy balances of the loop using component models for pressure loss, heat storage and heat transfer. In best-estimate plus uncertainty (BEPU) analyses, uncertainties in the parameters of these models are propagated to the quantities used to assess safety margins~\cite{dauria2012bepu}. Establishing the input distributions from separate-effect and integral experiments is the objective of inverse uncertainty quantification (IUQ). The OECD/NEA PREMIUM benchmark compared methods for quantifying these uncertainties~\cite{skorek2019premium}. The subsequent SAPIUM guidelines and their application in the ATRIUM project addressed the selection of experimental evidence and the evaluation of the resulting uncertainty estimates~\cite{baccou2020sapium,ghione2023atrium}. In earlier work, we used Bayesian IUQ to estimate several parameters jointly from complete transient records of a natural circulation experiment simulated with Flownex SE~\cite{YAO2026140531}.

The physical interpretation of these estimates depends on how the forward model represents the loop. For example, a reduction in the assumed hydraulic resistance can compensate for an underprediction of the buoyancy head. The calculated flow rate may then agree with the measurement even though the model misrepresents the temperature distribution around the loop. When the effects of a model discrepancy and a parameter change on the observations are difficult to distinguish, even a narrow posterior distribution can yield a biased estimate of a physical parameter~\cite{kennedy2001bayesian,brynjarsdottir2014discrepancy}. This ambiguity is particularly relevant when the experimental data constrain the integral response of a component more closely than its internal flow and temperature fields.

Coupling an STH code to a three-dimensional (3D) computational fluid dynamics (CFD) solver provides a means of examining this ambiguity. In a two-way calculation, the system supplies the time-dependent boundary conditions for the component, and the component response in turn modifies the subsequent evolution of the system. Experiments in the TALL-3D and NACIE-UP facilities have provided opportunities to test this feedback during changes in circulation~\cite{papukchiev2015tall3d,grishchenko2020tall3d,pucciarelli2020coupled}. In particular, Pucciarelli et al.~\cite{pucciarelli2020coupled} found that an independent STH calculation with selected parameters adjusted using CFD results could reproduce loop responses close to those of the coupled calculation for the conditions examined in NACIE-UP. The coupled calculation also resolved temperature variations within the bundle. Agreement at the loop scale thus leaves open the possibility that the two models attribute the measured transient to different combinations of hydraulic resistance and heat storage.

Previous uncertainty studies address complementary parts of this problem. High-resolution measurements have been used to infer uncertainties in the parameters and closure models of multiphase CFD solvers~\cite{liu2019multiphasebayes}. At the system scale, Liu et al.~\cite{liu2020sesamecoupled} propagated prescribed input uncertainties through a coupled ATHLET--ANSYS CFX model of TALL-3D and assessed their influence on the calculated transient. In the inverse problem for a two-way coupled loop, each trial set of parameters changes the boundary conditions experienced by the CFD component, whose transient response feeds back into the quantities compared with the measurements. For HLM loops, it remains unclear how much the inferred parameter distributions change when the forward model used for Bayesian calibration resolves this feedback.

The computational cost of evaluating the likelihood limits such comparisons. A single coupled transient in the present study requires about $25$ days of wall-clock time on 192 cores of a high-performance computing cluster, whereas direct Markov chain Monte Carlo (MCMC) sampling can require thousands of forward evaluations. One way to reduce the cost is to embed a data-driven closure in the system code~\cite{liu2022samml}. The information retained by this approach depends on the variables supplied to the closure. For instance, a steady-state map of mass flow rate, inlet temperature and heating power assigns the same outlet temperature to two states with identical inputs, even if the pins have stored different amounts of heat. During a rapid power reduction, the resulting error in heat release can affect the buoyancy head and hence the flow rate supplied to the closure at the next time step.

An alternative is to approximate the time histories produced by the coupled calculation. Each training trajectory then includes the effects of transient heat storage and the evolving interaction between the bundle and the loop. Principal component analysis combined with Gaussian process regression (PCA--GPR) allows a small set of parameter-dependent coefficients to represent these time histories~\cite{higdon2008computer,rasmussen2006gaussian}. With a budget of order $10^2$ coupled runs, however, a design covering the full prior range may leave few trajectories near the parameter combinations favoured by the measurements. The less expensive 1D model can help locate this region. Yet the change in bundle representation that motivates the coupled analysis may also shift the posterior away from the region sampled most densely. The design must therefore accommodate a possible shift in the posterior. Cross-validation at the original design points can then be supplemented by independent coupled calculations at parameter combinations selected after inference.

In this study, we quantify how resolving the fuel-pin simulator (FPS) in three dimensions changes the parameters inferred from a protected loss-of-flow transient in the NACIE-UP loop. In Test~3, shutting off the argon supply removes the gas-lift driving force. At the same time, the electrical power supplied to the FPS falls from 100 to 10~kW at 10~kW\,s$^{-1}$ to simulate the reduction in heat generation following a reactor trip. We compare a 1D Flownex SE model with a two-way Flownex SE--OpenFOAM model. During the coupled phase, Flownex SE supplies the mass flow rate, inlet temperature and wall heat flux to OpenFOAM, which returns the section-averaged outlet temperature and pressure drop across the FPS. We calibrate both models against the measured loop mass flow rate, the FPS inlet temperature and the inlet and outlet temperatures of the heat exchanger, and withhold the measured FPS outlet temperature for cross-validation. We use the same time grid, prior distributions and observation error model in both calibrations.

The 1D posterior guides the placement of the coupled runs. A Gaussian copula represents the dependence among the parameters, and a scrambled Sobol' sequence samples an expanded range around the 1D estimates. We train the PCA--GPR surrogate used to evaluate the coupled likelihood exclusively on the resulting 81 coupled trajectories. Implementing the surrogate in JAX~\cite{bradbury2018jax} provides gradients of the approximate log posterior for Metropolis-adjusted microcanonical Langevin Monte Carlo (MCLMC) sampling~\cite{robnik2023microcanonical,cabezas2024blackjax}. We then run the full coupled model at five additional parameter combinations selected from the posterior. At these points, the root-mean-square differences between the surrogate and the coupled solver are at most 0.14~K for the four loop temperatures. The same calculations provide the local temperature fields that are absent from the measured loop histories.

The comparison reveals a change in the inferred parameters as well as in the agreement with the experiment. The posterior means of the flow-coefficient and thermal-capacitance factors increase from 1.062 to 1.095 and from 1.130 to 1.252, respectively. For Test~3, the root-mean-square error in mass flow rate falls from 0.261 to 0.145~$\mathrm{kg\,s^{-1}}$ (44\%), while the heat-exchanger temperature errors remain close to $9~^\circ\mathrm{C}$ in both models. At the end of the power reduction, the coupled calculation gives a coolant temperature spread of 120~K near the heated-section exit. The peak solid temperature there exceeds the section-averaged coolant temperature by 94~K. Forty seconds after the end of the power reduction, a comparison of two selected posterior states shows that the state with hotter coolant in the peripheral sub-channels has cooler fluid in the central sub-channels. A single correction to the bulk outlet temperature cannot capture these opposing local responses.

\section{Methodology}
\label{sec:method}

\subsection{Overview of the coupled 1D--3D IUQ framework}
\label{sec:overview}

\begin{figure}[H]
\centering
\includegraphics[width=\linewidth]{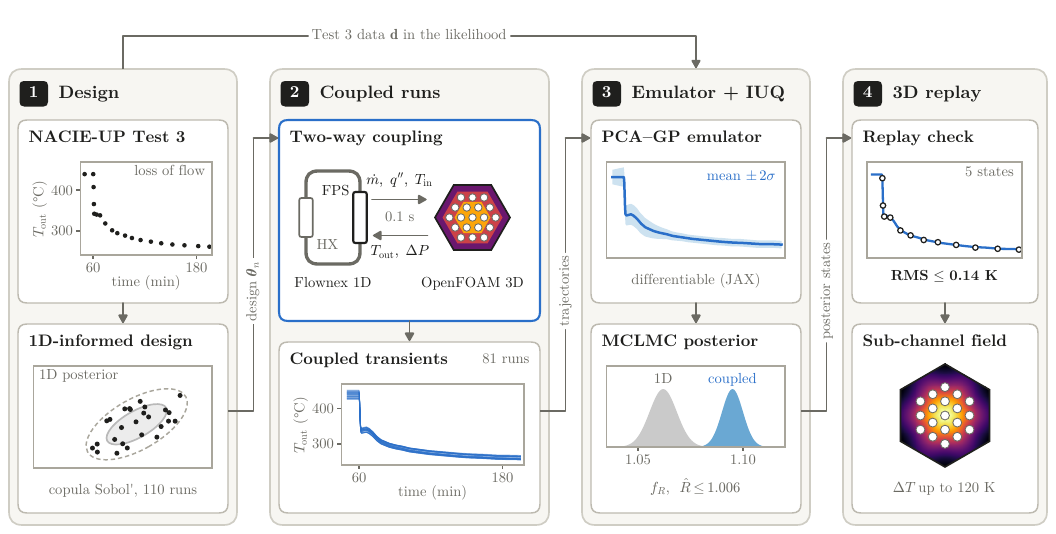}
\caption{IUQ framework calibrated against two-way coupled system--CFD transients. (1) Design (Stage~S1): the posterior of the 1D model for NACIE-UP Test~3 is transformed via a Gaussian-copula scrambled Sobol' sequence into design points $\btheta=[f_R,f_C,f_\lambda,P_b]^{\mathrm{T}}$ (Section~\ref{sec:design}). (2) Coupled runs (Stage~S2): each design point is evaluated by explicit two-way Flownex SE--OpenFOAM coupling (CFD exchange over $t=3600$--$7200~\mathrm{s}$ with $\Delta t_c=0.1~\mathrm{s}$, and the 1D model continued to $12{,}000~\mathrm{s}$); the 1D model provides the FPS boundary state $(\dot m_k,\,q^{\prime\prime}_k,\,T_{\mathrm{in},k})$, OpenFOAM returns $(T^{3D}_{\mathrm{out},k},\,\Delta P^{3D}_k)$, and the 1D closures are updated through $Q_{\mathrm{comp}}$ and $C^{\mathrm{FPS}}$; $N_{\mathrm{tr}}=81$ coupled transients form the training set. (3) Surrogate model and inference (Stages~S3--S4): the coupled trajectories train a differentiable JAX PCA--GPR surrogate model, on which the posterior of $\boldsymbol{\psi}=[f_R,f_C,f_\lambda,P_b,\log f]^{\mathrm{T}}$ is sampled with adjusted MCLMC using the Test~3 data $\mathbf{d}$ in the likelihood (inset: $f_R$ posterior of the 1D model in grey and of the coupled model in blue). (4) 3D replay (Stage~S5): five posterior-representative states are replayed with the full coupled model, verifying the surrogate model (RMS difference $\le0.14$~K in the loop temperatures) and recovering the sub-channel temperature fields.}
\label{fig:framework}
\end{figure}

The framework is summarised in Fig.~\ref{fig:framework}. The high-fidelity (HF) model $\MHF$ is the explicit two-way coupling of the Flownex SE system model of the NACIE-UP loop with a transient conjugate-heat-transfer OpenFOAM simulation of the FPS; the \emph{surrogate model} $\Mem$ is a statistical approximation of $\MHF$ trained exclusively on coupled transients. The 1D system model alone (Flownex SE without CFD) is used only to place the design points and as the baseline against which the coupled posterior is compared. The framework proceeds in five stages:
\begin{enumerate}
  \item[S1.] \emph{1D-informed space-filling design.} The posterior $p_{\mathrm{1D}}(\btheta\mid\mathbf{d})$ of the 1D model, taken from our previous study~\cite{YAOHierarchical}, is converted into a design $\{\btheta_n\}_{n=1}^{N}$ by a Gaussian-copula transformation of a scrambled Sobol' sequence whose marginal 5th--95th percentile intervals are widened outward by a factor of $1.2$, concentrating the runs around the 1D posterior while preserving its correlation structure and providing margin for posterior shift (Section~\ref{sec:design}).
  \item[S2.] \emph{Coupled runs at the design points.} $\MHF(\btheta_n)$ is evaluated for every design point on a national HPC system with the explicit coupling of Section~\ref{sec:coupling}.
  \item[S3.] \emph{Trajectory surrogate model.} A PCA--GPR surrogate model $\Mem$ of the coupled trajectories with pointwise predictive variance is trained, validated and exported as a differentiable JAX operator (Section~\ref{sec:emulator}).
  \item[S4.] \emph{Gradient-based inference.} The posterior $p(\btheta\mid\mathbf{d})$ is sampled with Metropolis-adjusted microcanonical Langevin Monte Carlo on $\Mem$ (Section~\ref{sec:bayes}).
  \item[S5.] \emph{Replay verification and 3D field recovery.} Posterior-representative states are replayed with $\MHF$ to independently verify the surrogate model across the posterior (including its tails) and recover the 3D sub-channel fields (Section~\ref{sec:res_3d}).
\end{enumerate}

\subsection{NACIE-UP facility and the protected loss-of-flow transient}
\label{sec:facility}

\begin{figure}[H]
\centering
\includegraphics[width=0.75\linewidth]{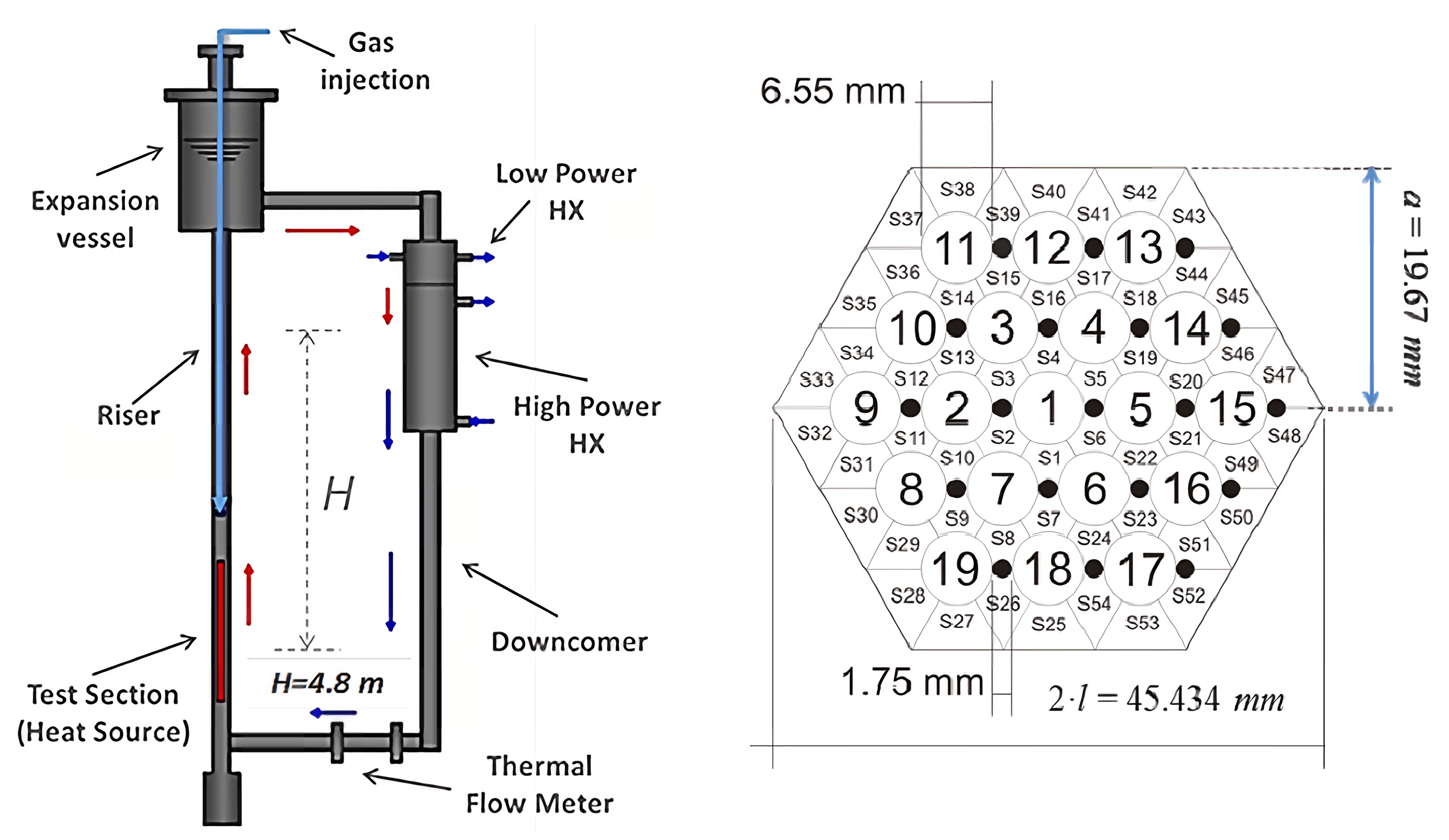}
\caption{Schematic layout of the NACIE-UP facility (left) and cross section of the fuel-pin simulator (right), adapted from~\cite{forgione2019posttest,PUCCIARELLI2020110392}.}
\label{fig:nacie_layout}
\end{figure}

NACIE-UP is a rectangular LBE loop at the ENEA Brasimone Research Centre designed for forced, mixed and natural circulation experiments relevant to HLM-cooled systems~\cite{forgione2019posttest}. As shown in Fig.~\ref{fig:nacie_layout}, it consists of a riser and a downcomer connected by horizontal pipes. The FPS is installed at the bottom of the riser and the heat exchanger (HX) in the upper part of the downcomer; the elevation difference between the heated region and the HX provides the buoyancy head for natural circulation. An argon injection system downstream of the FPS provides gas-lift enhanced circulation, and an expansion vessel at the top of the riser separates the gas, accommodates thermal expansion and acts as pressuriser. The HX transfers heat to a secondary water circuit through a double-wall arrangement whose gap is filled with a conducting powder~\cite{rozzia2015}.

The FPS is a hexagonal duct containing an electrically heated 19-pin bundle, approximately $1.33~\mathrm{m}$ long, with an unheated entrance region, an active length of approximately $600~\mathrm{mm}$ and an unheated discharge region. The pins have a diameter of approximately $6.55~\mathrm{mm}$ and are arranged on a triangular lattice with a pitch of approximately $8.4~\mathrm{mm}$; each pin is wrapped by a $1.75~\mathrm{mm}$ wire with an axial pitch of approximately $262~\mathrm{mm}$, forming 54 sub-channels (24 interior, 18 edge and 12 corner). The wire-wrapped bundle induces cross-flow, sub-channel mixing, local temperature non-uniformity and complex pressure losses that cannot be represented by one-dimensional correlations, and it is therefore selected as the 3D domain.

The target transient is the protected loss-of-flow test (Test~3, denoted T3) of the NACIE-UP campaign. After the loop has reached a steady state, the argon injection is reduced from $20$ to $0~\mathrm{Nl\,min^{-1}}$ and the FPS power is reduced from $100$ to $10~\mathrm{kW}$ at $10~\mathrm{kW\,s^{-1}}$, while the secondary water flow rate is kept at $10~\mathrm{m^3\,h^{-1}}$. T3 is selected because it reproduces, at the scale of the facility, the sequence of a protected
loss-of-flow transient in an HLM-cooled reactor. The stop of the argon injection removes the
gas-lift driving head, which plays the role of the primary pumps, and therefore corresponds to a
trip of the primary circulation. The simultaneous power reduction to $10\%$ of the nominal value
corresponds to the reactor scram, with the residual power standing in for the decay heat, while
the secondary circuit, kept at constant flow, provides the heat sink. The loop thus moves from a
gas-lift-enhanced regime to natural circulation, with a coupled reduction of driving force and
heat source. Because the natural-circulation flow rate is in turn set by the buoyancy of the
temperature field that the flow transports, flow and temperature are strongly coupled during
this transition, and the heat stored in the pins and structures is released while the flow is
still decreasing. In this period the FPS passes through a mixed-convection regime at decreasing
flow rate, in which the wire-induced cross-flow, sub-channel mixing and conjugate heat transfer
are expected to depart most from one-dimensional correlations, which are mostly derived for
forced convection. This is the part of the transient in which a 3D representation of the FPS is
most relevant, and it is the window over which the CFD exchange is active
(Section~\ref{sec:coupling}). The measured channels used in this work are the FPS outlet and inlet temperatures, the HX inlet and outlet temperatures and the loop mass flow rate, recorded between approximately 0 and 250~min.

\subsection{One-dimensional system model and uncertain parameters}
\label{sec:1d}

\begin{figure}[H]
\centering
\includegraphics[width=0.75\linewidth]{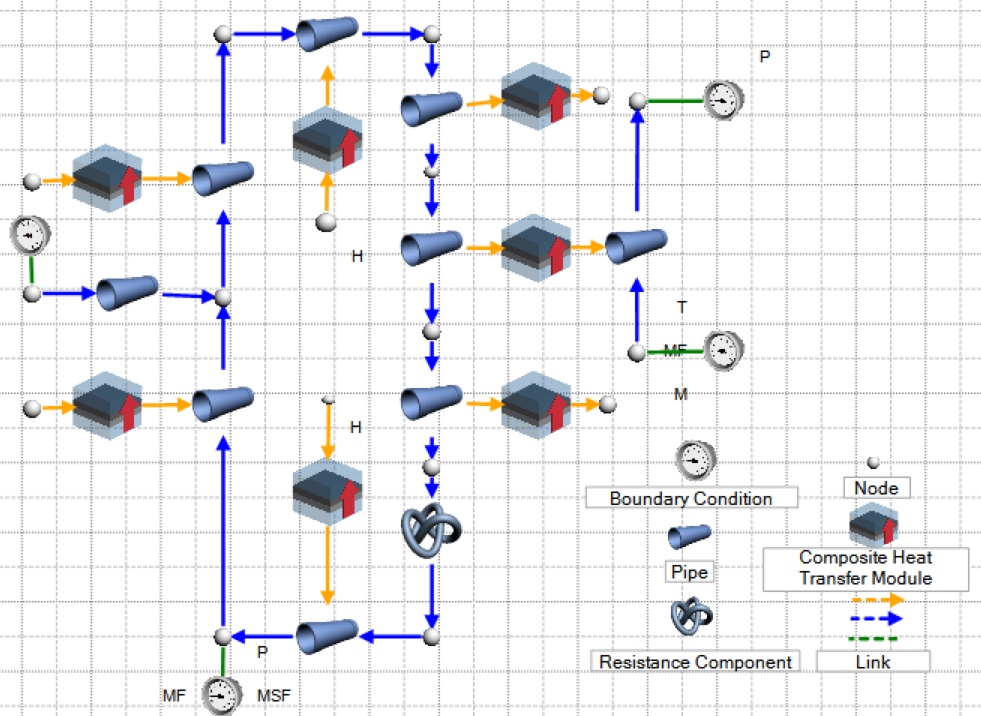}
\caption{Flownex SE nodalization of the NACIE-UP loop.}
\label{fig:flownex_layout}
\end{figure}

The loop is modelled in Flownex SE~\cite{flownex2023} with the nodalization of Fig.~\ref{fig:flownex_layout}, which represents the FPS, riser, expansion vessel, HX, downcomer and connecting pipes. The model solves the one-dimensional mass, momentum and energy equations and predicts the transient loop mass flow rate, pressure distribution and component temperatures. The FPS is represented by an equivalent heated flow path with prescribed power and hydraulic resistance, the HX by a coupled primary--secondary heat-transfer component, and environmental heat losses by ambient heat-transfer coefficients that lump insulation and external convection; trace heating is included to prevent LBE freezing at low power.

Four physical parameters, $\btheta=[f_R, f_C, f_\lambda, P_b]^{\mathrm{T}}$, are calibrated, together with a model-error scale $\log f$ (Table~\ref{tab:prior}, Section~\ref{sec:bayes}). The power bias $P_b$ (kW) is added to the nominal FPS power and represents the uncertainty of the electrical power delivered to the coolant. The loop flow-coefficient factor $f_R$ scales the inverse of the reference hydraulic-resistance coefficient,
\begin{equation}
\frac{1}{C_k} = f_R\,\frac{1}{C_{k,\mathrm{ref}}} \qquad \left(\text{i.e., } C_k = \frac{C_{k,\mathrm{ref}}}{f_R}\right), \qquad C_{k,\mathrm{ref}} = 2.7\times10^{5},
\label{eq:fR}
\end{equation}
where $C_{k,\mathrm{ref}}$ is the best-estimate resistance coefficient of~\cite{YAO2026140531}; a larger $f_R$ therefore corresponds to lower effective hydraulic resistance (friction, junction and local losses) and a higher loop mass flow rate. The thermal-capacitance factor $f_C$ scales the volumetric heat capacity of the outer conduction layer,
\begin{equation}
C_v = f_C\,C_{v,\mathrm{ref}}, \qquad C_{v,\mathrm{ref}} = 4500~\mathrm{kJ\,m^{-3}\,K^{-1}},
\label{eq:fC}
\end{equation}
and represents the uncertain thermal storage of walls, insulation and lumped solid structures, which controls the delay and damping of the temperature response during the transient. The powder-gap conductivity factor $f_\lambda$ perturbs the reference conductivity of the HX powder gap~\cite{rozzia2015},
\begin{equation}
\lambda_{p,\mathrm{ref}}(T)=4.0794\times10^{-6}T^{2}+5.5745\times10^{-4}T-0.8694,
\end{equation}
with $T$ in K and $\lambda_{p}$ in $\mathrm{W\,m^{-1}\,K^{-1}}$, through a smooth temperature-dependent distortion,
\begin{equation}
\begin{gathered}
\lambda_p(T)=\lambda_{p,\mathrm{ref}}(T)\left[1+\varepsilon_\lambda f_\lambda\,\phi(T)\right],\\
\phi(T)=\frac{2\,(T-T_{\mathrm{mid}})}{T_{\max}-T_{\min}},\qquad T_{\mathrm{mid}}=\tfrac12(T_{\min}+T_{\max})\ ,
\end{gathered}
\label{eq:flambda}
\end{equation}
with $\varepsilon_\lambda=0.15$, $T_{\min}=500~\mathrm{K}$ and $T_{\max}=800~\mathrm{K}$; $f_\lambda=0$ recovers the reference correlation.

\subsection{3D CFD model of the fuel-pin simulator}
\label{sec:3d}

\begin{figure}[H]
\centering
\includegraphics[width=\linewidth]{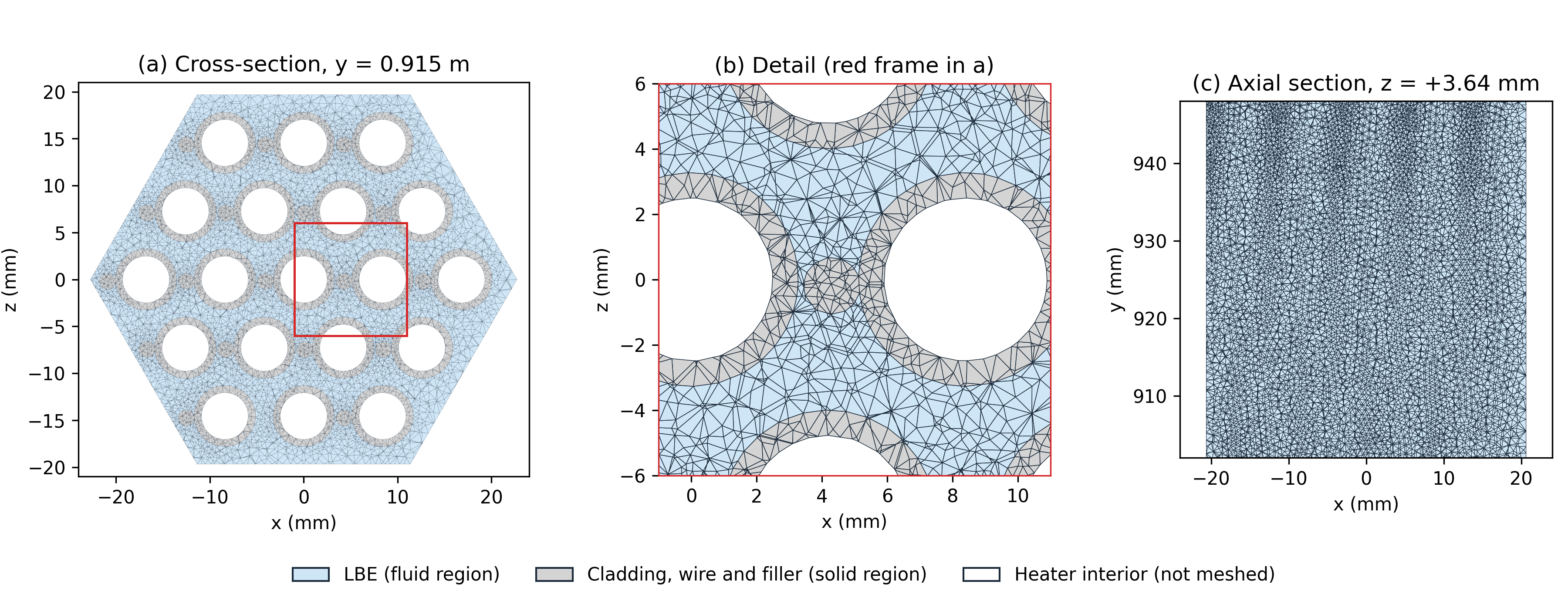}
\caption{OpenFOAM mesh of the FPS: (a) cross-section in the middle of the heated section ($y=0.915$~m), (b) detail of two pins with cladding and wire, (c) axial section in a row gap ($z=+3.64$~mm). The mesh contains $19.36\times10^{6}$ fluid and $13.79\times10^{6}$ solid cells; the heater interiors are not meshed.}
\label{fig:cfd_mesh}
\end{figure}

The 3D domain comprises the FPS fluid region and the surrounding solid structures relevant to conjugate heat transfer (CHT). In the 3D coordinate system, the axial coordinate $y$ runs vertically along the $1.33~\mathrm{m}$ bundle, with the active heated section spanning $y=0.623$--$1.223~\mathrm{m}$ and the bundle cross-section lying in the $(x,z)$ plane. The transient solution is obtained with OpenFOAM v2412~\cite{weller1998tensorial} using a multi-region CHT formulation with separate fluid and solid meshes coupled through the pin and wrapper interfaces. Turbulence is modelled with the $k$--$\omega$ SST model~\cite{menter1994two}. Temperature-dependent LBE properties are taken from the OECD/NEA handbook~\cite{nea2015handbook}, and the cladding, fillers and wires form a single solid region. The heater-rod interiors are not meshed; the FPS power is imposed as a uniform heat flux on the inner cladding surface. The mesh (Fig.~\ref{fig:cfd_mesh}) contains $19.36\times10^{6}$ fluid and $13.79\times10^{6}$ solid cells and is decomposed into 192 sub-domains on two nodes. The transient is solved with \texttt{chtMultiRegionCoupledFoam}, an in-house extension of \texttt{chtMultiRegionFoam} (OpenFOAM v2412) that implements the exchange described in Section~\ref{sec:coupling}, with a physical time step $\Delta t_{\mathrm{CFD}}=0.01~\mathrm{s}$ and four outer and four inner (PIMPLE) correctors.

\begin{figure}[H]
\centering
\includegraphics[width=0.78\linewidth]{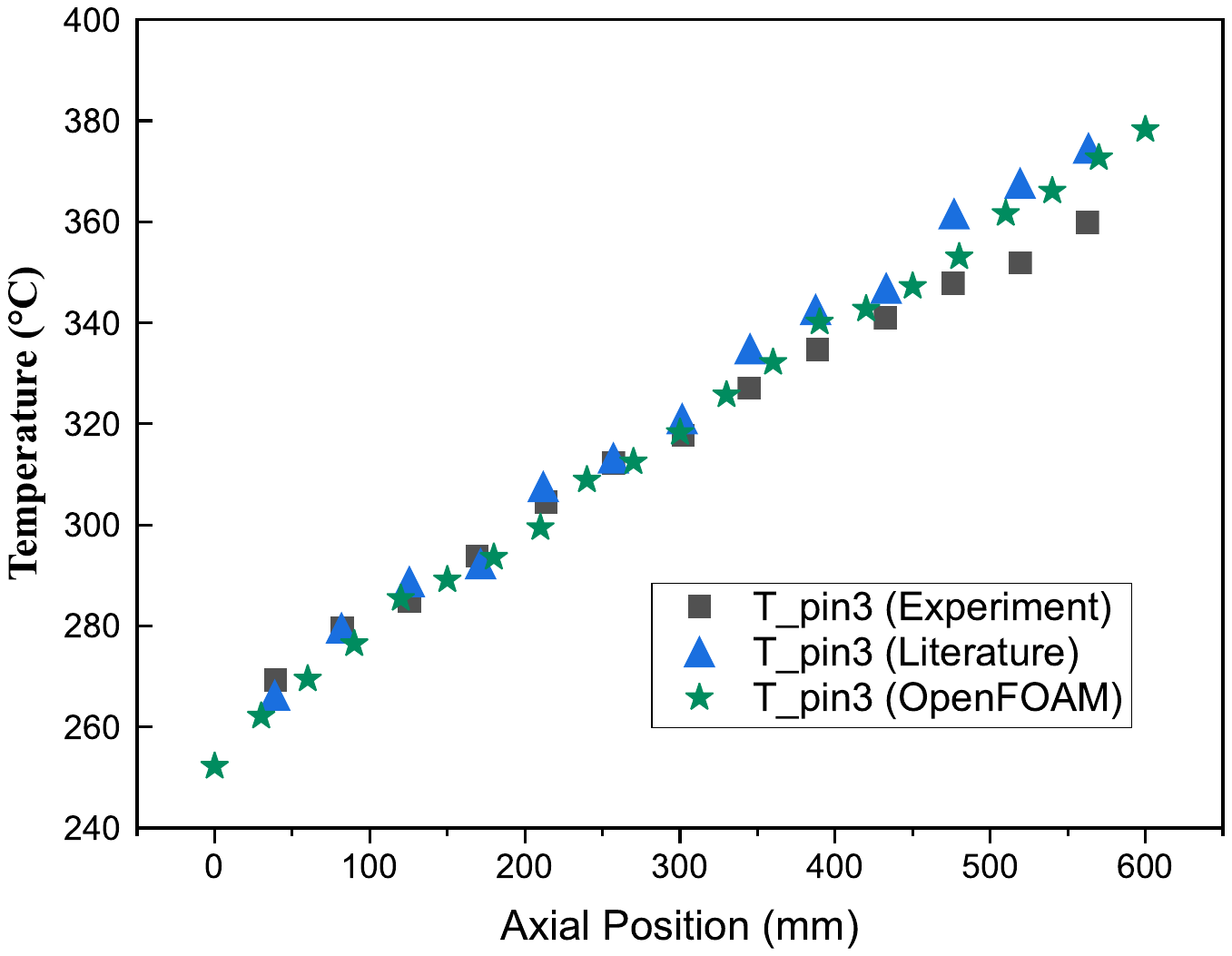}
\caption{Surface temperature of Pin~3 along the heated length for the pre-transient steady state of Test~1: measurement (squares), Ansys Fluent results of~\cite{PUCCIARELLI2020110392} (triangles) and the present CFD solution.}
\label{fig:vv}
\end{figure}

Before the CFD model is used inside the coupled simulations, it is validated against the pre-transient steady state of Test~1 of the same campaign, with an FPS power of $50~\mathrm{kW}$, an LBE mass flow rate of $3.81~\mathrm{kg\,s^{-1}}$, an inlet temperature of $250.8~^\circ\mathrm{C}$ and an argon injection of $20~\mathrm{Nl\,min^{-1}}$~\cite{PUCCIARELLI2020110392}. The comparison uses the surface temperature of Pin~3 along the heated length, for which both the measurements and the Ansys Fluent results of Pucciarelli et al.~\cite{PUCCIARELLI2020110392} are available (Fig.~\ref{fig:vv}). The thermocouples are located at 13 positions between $39$ and $562$~mm from the start of the heated section. The CFD solution (OpenFOAM) is evaluated every $30$~mm from $0$ to $600$~mm, and its values at the thermocouple positions are obtained by linear interpolation.

The measured temperature rises almost linearly from $269~^\circ\mathrm{C}$ at $39$~mm to $360~^\circ\mathrm{C}$ at $562$~mm, an increase of $91$~K. The CFD solution reproduces both the level and the shape of this profile. At the thermocouple positions it deviates from the measurement by $+1.7$~K on average, with a root-mean-square (RMS) deviation of $5.4$~K, i.e.\ $0.9\%$ of the absolute temperature, and the deviation does not exceed $5$~K up to $390$~mm.

Towards the end of the heated section the CFD solution overpredicts the measurement, by up to about $11$~K at the last thermocouple. The Ansys Fluent results of~\cite{PUCCIARELLI2020110392} show the same overprediction, with a slightly larger deviation, and the present solution agrees closely with them along the whole heated length. Pucciarelli et al.~\cite{PUCCIARELLI2020110392} attributed this discrepancy to a possible non-uniformity of the supplied power or to a mispositioning of the thermocouples. The overprediction lies on the conservative side for the cladding temperature. In summary, the comparison suggests that the model reproduces the steady-state conjugate heat transfer between the pins and the coolant. The transient behaviour of the coupled model is assessed at the level of the loop in Section~\ref{sec:res_compare}.

\subsection{Explicit two-way 1D--3D coupling}
\label{sec:coupling}

The coupling is of the overlapping-domain, explicit (staggered) type: the FPS remains part of the 1D loop, which carries the global conservation equations and the system-scale inertia, while the 3D solution supplies the thermal and hydraulic response of the same component. Before the transient the 1D model advances the loop to the pre-trip state; the CFD solution is initialised from a converged pre-transient state of the FPS (warm start). Coupling is active from $t_0=3600~\mathrm{s}$, when the power ramp-down from $100$ to $10~\mathrm{kW}$ at $10~\mathrm{kW\,s^{-1}}$ starts (it is complete by $t=3610~\mathrm{s}$), until $t=7200~\mathrm{s}$ ($120~\mathrm{min}$), the window that covers the power trip, the transition from forced to natural circulation and the subsequent development of natural circulation, with a coupling interval $\Delta t_c=0.1~\mathrm{s}$.

At the beginning of exchange window $k$ ($t_k=t_0+k\,\Delta t_c$), the 1D model provides the interface vector
\begin{equation}
\mathbf{u}_k=\left[\dot m_k,\; q''_k,\; T_{\mathrm{in},k}\right]^{\mathrm{T}},\qquad q''_k=\frac{P_{\mathrm{FPS}}(t_k)-Q_{\mathrm{comp},k}}{A_h},
\label{eq:interface_in}
\end{equation}
where $\dot m_k$ is the FPS mass flow rate, $T_{\mathrm{in},k}$ is the FPS inlet temperature and $A_h=0.179~\mathrm{m^2}$ is the heated area. Here $P_{\mathrm{FPS}}(t_k)$ is the total heat input applied to the 1D FPS node at $t_k$ (viz., the electrical power plus the compensating heat source $Q_{\mathrm{comp},k}$ of Eq.~\eqref{eq:qcomp}). Subtracting $Q_{\mathrm{comp},k}$ recovers the electrical power, so that the compensation is not counted twice in the wall heat flux $q''_k$. The CFD solver advances the transient over $[t_k,t_{k+1}]$ with these boundary conditions held constant ($10$ CFD steps of $0.01$~s per window) and returns the section-averaged outlet temperature and the FPS pressure drop at $t_{k+1}$,
\begin{equation}
\mathbf{r}_k=\left[T^{3D}_{\mathrm{out},k},\;\Delta P^{3D}_k\right]^{\mathrm{T}}.
\label{eq:interface_out}
\end{equation}
The 3D response is imposed on the 1D model through two closure updates. The thermal mismatch $\delta T_k=T^{3D}_{\mathrm{out},k}-T^{1D}_{\mathrm{out},k}$ is converted into a compensating heat source of the 1D FPS node,
\begin{equation}
\begin{gathered}
Q_{\mathrm{comp},k+1}=Q_{\mathrm{comp},k}+\dot m_k\,c_{p,k}\,\widetilde{\delta T}_k ,\qquad Q_{\mathrm{comp},0}=0,\\
\widetilde{\delta T}_k=(1-X)\,\delta T_k+X\,\widetilde{\delta T}_{k-1},
\end{gathered}
\label{eq:qcomp}
\end{equation}
so that the 1D energy balance reproduces the CFD outlet temperature, including the transient heat storage of the CHT solid that the 1D node does not resolve. The hydraulic mismatch $\delta P_k=\Delta P^{3D}_k-\Delta P^{1D}_k$ is removed by updating the FPS resistance coefficient such that the 1D momentum equation reproduces $\Delta P^{3D}_k$ at the current flow rate,
\begin{equation}
\begin{gathered}
C^{\mathrm{FPS}}_{k,k+1}=\frac{\Delta P^{\mathrm{el}}_k+\widetilde{\delta P}_k}{\rho_k\,Q_k^{2}},\\
\widetilde{\delta P}_k=(1-X)\,\delta P_k+X\,\widetilde{\delta P}_{k-1},
\end{gathered}
\label{eq:ck}
\end{equation}
where $\Delta P^{\mathrm{el}}_k$ is the current pressure drop across the empirical resistance element of the FPS branch, $\rho_k$ the LBE density and $Q_k$ the volumetric flow rate; the coefficient enters the 1D model as $\Delta p=C^{\mathrm{FPS}}\rho Q^{2}$. Both corrections use the same weak under-relaxation factor $X=0.01$. The 1D model then advances to $t_{k+1}$ and the next window begins. The exchange continues until $t=7200~\mathrm{s}$ ($120~\mathrm{min}$). Between $120$ and $200~\mathrm{min}$, the loop flow and temperatures gradually stabilise and three-dimensional effects within the FPS become less important. To reduce the computational cost, the 1D model therefore continues from $7200$ to $12{,}000~\mathrm{s}$ ($120$--$200~\mathrm{min}$) without further CFD exchange to cover the long-term natural-circulation cooldown recorded in the experiment.

\subsection{1D-informed design and PCA--GPR surrogate model}
\label{sec:design}

A single coupled 1D--3D transient is computationally expensive, so that only about a hundred of them can be afforded. Spreading these runs over the whole prior range would leave the region of high posterior probability sparsely sampled, and a surrogate model of comparable accuracy over the full range would require considerably more training runs. The coupled runs are therefore concentrated in the region where the posterior is expected, while still covering that region uniformly. Since the coupled model differs from the 1D model only in the representation of the FPS, its posterior is expected to shift with respect to the 1D posterior but not to move far from it. The posterior of a previous calibration of the 1D model is therefore used as the starting region of the design. The design distribution is the posterior of the 1D system model, $q(\btheta)=p_{\mathrm{1D}}(\btheta\mid\mathbf{d})$, taken from our previous study~\cite{YAOHierarchical}, in which the same test was calibrated with a 20-walker ensemble slice sampler~\cite{karamanis2021ensemble} following the IUQ procedure of~\cite{YAO2026140531}. Its $M=9{,}600$ posterior samples $\{\btheta^{(m)}\}$ are used only to generate the design points. The separate 1D calibration of Test~3 that serves as the baseline of the predictive comparison is described in Section~\ref{sec:mclmc}. The $N$ design points are generated from these samples by scrambled Sobol' sampling~\cite{sobol1967distribution} combined with a Gaussian copula, so that they follow the marginal distributions and the rank correlations of the 1D posterior while covering its support uniformly.
To anticipate a shift in the posterior when the 1D FPS is replaced by the 3D CFD domain, each marginal support is broadened by widening the 5th--95th percentile interval $[q_{0.05,j},\,q_{0.95,j}]$ of $q$ outward by a factor of $1.2$: to $[q_{0.05,j}/1.2,\;1.2\,q_{0.95,j}]$ for $q_{0.05,j}>0$ and to $[1.2\,q_{0.05,j},\;1.2\,q_{0.95,j}]$ for $q_{0.05,j}<0$ (scaling the magnitude outward while preserving sign), while preserving the posterior centre and rank-correlation structure of the Gaussian copula and maintaining uniform space-filling coverage across the expanded region. Compared with a design over the full prior support, this places all coupled runs in a neighbourhood of the expected posterior and keeps their number small. The design support is, however, bounded. The accuracy of the surrogate model over the coupled posterior, including its tails, is therefore checked by independent full coupled replays (Section~\ref{sec:res_3d}). 

\label{sec:emulator}The coupled trajectories computed at these design points are emulated by a trajectory-level PCA--GPR surrogate model. For each output $o$ (Table~\ref{tab:emulator}), the $N_{\mathrm{tr}}=81$ training trajectories are stored as $\mathbf{Y}^{(o)}\in\mathbb{R}^{N_{\mathrm{tr}}\times T_o}$, where $T_o=125$ for the 1D loop observables on the time grid $0$--$11{,}880~\mathrm{s}$ ($0$--$198~\mathrm{min}$), and $T_o$ equals the number of coupling-grid points in the focused 3D transition analysis window $3600$--$4080~\mathrm{s}$ (which captures the power trip and the transition from forced to natural circulation) for the CFD-resolved FPS quantities. After subtraction of the sample mean $\bar{\mathbf{y}}^{(o)}$, the thin singular value decomposition $\mathbf{Y}^{(o)}-\mathbf{1}\bar{\mathbf{y}}^{(o)\mathrm{T}}=\mathbf{U}\mathbf{S}\mathbf{V}^{\mathrm{T}}$ yields orthonormal temporal modes $\boldsymbol{\varphi}_\ell$ (rows of $\mathbf{V}^{\mathrm{T}}$). The first $L_o$ modes, chosen to retain $99.99\%$ of the variance ($L_o\le8$), define the reduced representation
\begin{equation}
\mathbf{y}^{(o)}(\btheta)\approx\bar{\mathbf{y}}^{(o)}+\sum_{\ell=1}^{L_o}a_\ell(\btheta)\,\boldsymbol{\varphi}_\ell ,
\label{eq:pca}
\end{equation}
in the spirit of~\cite{higdon2008computer}. Each score $a_\ell(\btheta)$ is modelled by an independent GP on the standardised inputs $\mathbf{x}=(\btheta-\boldsymbol{\mu}_x)/\boldsymbol{\sigma}_x$~\cite{rasmussen2006gaussian},
\begin{equation}
\begin{gathered}
a_\ell(\mathbf{x})\sim\mathcal{GP}\!\left(m_\ell,\;k_\ell(\mathbf{x},\mathbf{x}')\right),\\
k_\ell(\mathbf{x},\mathbf{x}')=s_\ell^2\left(1+\sqrt5\,r+\tfrac53 r^2\right)e^{-\sqrt5\,r}+\sigma_{n,\ell}^2\,\delta_{\mathbf{x}\mathbf{x}'},\\
r^2=\sum_{j=1}^{4}\frac{(x_j-x'_j)^2}{\ell_{j}^{2}},
\end{gathered}
\label{eq:gp}
\end{equation}
i.e.\ a Mat\'ern-5/2 kernel with automatic relevance determination and a white-noise term that absorbs residual numerical noise of the coupled solution. Hyperparameters are obtained by maximising the log marginal likelihood with multiple restarts. The GP posterior means $\hat a_\ell$ and variances $\hat s^2_\ell$ give the surrogate prediction and its pointwise variance,
\begin{equation}
\hat{\mathbf{y}}^{(o)}(\btheta)=\bar{\mathbf{y}}^{(o)}+\sum_{\ell}\hat a_\ell(\btheta)\boldsymbol{\varphi}_\ell,\qquad
\hat\sigma^2_{o}(\btheta,t_i)=\sum_{\ell}\hat s^2_\ell(\btheta)\,\varphi_{\ell,i}^2+\sigma^2_{\mathrm{tr},o}(t_i),
\label{eq:emu_var}
\end{equation}
where $\sigma^2_{\mathrm{tr},o}$ is the truncation error of Eq.~\eqref{eq:pca} estimated on the training set.

Accuracy is assessed by eight-fold cross-validation with the coefficient of prediction $Q^2=1-\sum(\hat y-y)^2/\sum(y-\bar y)^2$ (computed against the across-case variability at each time), the root-mean-square error and the empirical coverage of the 95\% prediction intervals. A degree-two polynomial regression of the same scores serves as a baseline.

For gradient-based inference the trained surrogate model is exported to a pure JAX function~\cite{bradbury2018jax}: the training inputs, the GP weight vectors $\boldsymbol{\alpha}_\ell=\mathbf{K}_\ell^{-1}\mathbf{a}_\ell$, the kernel hyperparameters, the output normalisation and the modes are stored as arrays, and the predictive mean is evaluated as $\hat a_\ell(\mathbf{x})=m_\ell+\mathbf{k}_\ell(\mathbf{x})^{\mathrm{T}}\boldsymbol{\alpha}_\ell$. The JAX operator reproduces the reference implementation to within $2\times10^{-8}$ in all fields and provides exact gradients $\nabla_{\btheta}\hat{\mathbf{y}}$ by automatic differentiation.

\subsection{Bayesian calibration and posterior evaluation}
\label{sec:bayes}

 The calibration uses $N_c=4$ measured channels: the FPS inlet temperature, the HX inlet and outlet temperatures (in $^\circ\mathrm{C}$) and the loop mass flow rate (in $\mathrm{kg\,s^{-1}}$). The FPS outlet temperature is withheld from the calibration and used for cross-validation (Section~\ref{sec:res_xval}). Following~\cite{YAO2026140531}, Bayesian calibration is performed over the calibration window $t_i=0,0.5,\ldots,150~\mathrm{min}$ ($N_t=301$, i.e.\ $1{,}204$ data points) by linear interpolation onto a uniform $0.5~\mathrm{min}$ grid, with the pre-transient steady value held before the first recorded sample. The remaining portion of the simulated trajectory ($150$--$198~\mathrm{min}$, up to $11{,}880~\mathrm{s}$) is held out as an out-of-window temporal extrapolation validation interval. The surrogate output is mapped to the same grid by linear interpolation, $y_{c,i}(\btheta)=\mathcal{I}_{t_i}[\hat{\mathbf{y}}^{(c)}(\btheta)]$. The observation model is
\begin{equation}
d_{c,i}=y_{c,i}(\btheta)+\delta_{c,i}+e_{c,i},
\label{eq:obs}
\end{equation}
with measurement error $e_{c,i}\sim\mathcal{N}(0,\sigma^2_{\mathrm{exp},c,i})$ and model discrepancy $\delta_{c,i}\sim\mathcal{N}(0,\sigma^2_{\mathrm{disc},c,i})$. The experimental standard deviation is relative, $\sigma_{\mathrm{exp},c,i}=a_c|d_{c,i}|+b_c$, with $a_c=0.75\%$ for temperatures and $a_c=4\%$ for the mass flow rate ($b_c=0$ and $10^{-6}~\mathrm{kg\,s^{-1}}$), and the discrepancy is proportional to the model response through the inferred scale $f=\exp(\log f)$, $\sigma_{\mathrm{disc},c,i}=f\,|y_{c,i}(\btheta)|$. The log-likelihood is
\begin{equation}
\begin{gathered}
\log p(\mathbf{d}\mid\btheta,\log f)=-\frac12\sum_{c=1}^{N_c}\sum_{i=1}^{N_t}\left[\log\!\left(2\pi\sigma^2_{c,i}\right)+\frac{\left(d_{c,i}-y_{c,i}(\btheta)\right)^2}{\sigma^2_{c,i}}\right],\\
\sigma^2_{c,i}=f^2y_{c,i}^2+\sigma^2_{\mathrm{exp},c,i}.
\end{gathered}
\label{eq:loglik}
\end{equation}
The surrogate variance of Eq.~\eqref{eq:emu_var} is three to four orders of magnitude smaller than $\sigma^2_{\mathrm{exp}}$ for the temperature channels within the design support (Section~\ref{sec:res_emulator}) and is therefore not added to $\sigma^2_{c,i}$; outside the design support this assumption must be checked, which is verified directly by the independent full coupled replays of Section~\ref{sec:res_3d}.

The prior of $\boldsymbol{\psi}=[f_R,f_C,f_\lambda,P_b,\log f]^{\mathrm{T}}$ is a product of Gaussians in standardised coordinates, $\eta_j=(\psi_j-\mu_j)/s_j\sim\mathcal{N}(0,1)$, truncated to the admissible box $[\psi_j^{\min},\psi_j^{\max}]$ (Table~\ref{tab:prior}). To sample a bounded posterior with a gradient-based method, the parameters are mapped to unconstrained coordinates $\boldsymbol{\upsilon}\in\mathbb{R}^5$ by $\psi_j=\psi_j^{\min}+(\psi_j^{\max}-\psi_j^{\min})\,\varsigma(\upsilon_j)$, with $\varsigma$ the logistic function, and the target density becomes
\begin{equation}
\begin{split}
\log\pi(\boldsymbol{\upsilon})={}&\log p\!\left(\mathbf{d}\mid\boldsymbol{\psi}(\boldsymbol{\upsilon})\right)-\frac12\sum_{j}\eta_j^2(\boldsymbol{\upsilon})\\
&+\sum_{j}\log\!\Big[(\psi_j^{\max}-\psi_j^{\min})\,\varsigma(\upsilon_j)\big(1-\varsigma(\upsilon_j)\big)\Big]+\mathrm{const},
\end{split}
\label{eq:target}
\end{equation}
where the last term is the log-Jacobian of the transformation. This reparameterisation removes the hard boundaries that otherwise cause trajectories of Hamiltonian-type samplers to stick or be rejected.

\begin{table}[H]
\centering
\small

\caption{Prior distributions and admissible ranges of the calibrated parameters.}
\label{tab:prior}
\resizebox{\linewidth}{!}{%
\begin{tabular}{llccc}
\toprule
Parameter & Description & Prior mean $\mu_j$ & Prior s.d.\ $s_j$ & Bounds $[\psi_j^{\min},\psi_j^{\max}]$ \\
\midrule
$f_R$ & flow-coefficient factor & 1.0 & 0.5 & $[0.4,\,1.5]$ \\
$f_C$ & thermal-capacitance factor & 1.0 & 0.3 & $[0.4,\,1.5]$ \\
$f_\lambda$ & powder-gap conductivity factor & 0.0 & 0.5 & $[-2,\,2]$ \\
$P_b$ & power bias (kW) & 0.0 & 1.0 & $[-2,\,2]$ \\
$\log f$ & model-error scale & $-4.0$ & 2.0 & $[-12,\,0]$ \\
\bottomrule
\end{tabular}}
\end{table}

\label{sec:mclmc} The posterior of Eq.~\eqref{eq:target} is sampled with the Metropolis-adjusted MCLMC algorithm as implemented in BlackJAX~\cite{robnik2023microcanonical,cabezas2024blackjax}. Microcanonical dynamics evolve the position $\boldsymbol{\upsilon}$ together with a velocity $\mathbf{u}$ of fixed unit norm,
\begin{equation}
\dot{\boldsymbol{\upsilon}}=\mathbf{M}^{-1/2}\mathbf{u},\qquad
\dot{\mathbf{u}}=\frac{1}{D-1}\left(\mathbf{I}-\mathbf{u}\mathbf{u}^{\mathrm{T}}\right)\mathbf{M}^{-1/2}\nabla\log\pi(\boldsymbol{\upsilon}),
\label{eq:mchmc}
\end{equation}
so that the stationary distribution of the position is $\pi$ without the kinetic-energy fluctuations of Hamiltonian Monte Carlo~\cite{robnik2023microcanonical}; here $D=5$ is the dimension of $\boldsymbol{\upsilon}$ and $\mathbf{M}$ is a diagonal preconditioner. The dynamics are integrated with a symplectic scheme of step size $\epsilon$ over a trajectory of length $L$ that is randomised at every iteration, and each trajectory is accepted or rejected by a Metropolis--Hastings test on the accumulated energy error, which removes the discretisation bias of the unadjusted algorithm. The step size, the trajectory length and $\mathbf{M}$ are tuned during a warm-up phase to a target acceptance rate of $0.9$. For the coupled calibration, four chains are run from the prior centre with $100$ tuning and $6{,}000$ sampling iterations each; discarding the first $500$ iterations leaves $22{,}000$ draws. Convergence is assessed with the potential scale reduction factor $\Rhat$ and the effective sample size (ESS)~\cite{gelman1992inference,vehtari2021rank}.

For the 1D comparison, a separate differentiable surrogate model of the 1D model is trained on $629$ Flownex SE runs, with six principal components for the five output channels, and calibrated in the same way with the same experimental channels, time grid, priors and observational error model. Its four chains, started from dispersed initial states, run $18{,}000$ iterations each; discarding the first $1{,}500$ leaves $66{,}000$ draws ($\Rhat<1.001$ for all five parameters).

\label{sec:support} Posterior-predictive bands are obtained by propagating posterior samples through each model and adding the calibrated model error to each trajectory. First-order sensitivity indices for the correlated posterior inputs are estimated as $S_j=\mathrm{Var}\!\left[\mathbb{E}(Y\mid\theta_j)\right]/\mathrm{Var}(Y)$ by quantile binning of the posterior samples, where $Y$ is the surrogate-model prediction without the model-error term, so that the indices apportion the part of the output variance that arises from the parameters; because the inputs are dependent, the $S_j$ need not sum to one.

To compare the posteriors of the 1D and coupled models on equal terms, each posterior is evaluated in its own model and scored against the experiment with the root-mean-square deviation of each channel and the normalised discrepancy over all five measured channels, i.e.\ the four calibration channels and the FPS outlet temperature withheld from the calibration,
\begin{equation}
\mathcal{S}=\left[\frac{1}{\sum_c n_c}\sum_{c=1}^{5}\sum_{i=1}^{n_c}\left(\frac{y_{c}(\tau_i)-d_{c}(\tau_i)}{a_c\,|d_c(\tau_i)|}\right)^{2}\right]^{1/2},
\label{eq:score}
\end{equation}
evaluated on a uniform 0.5-min grid $\tau_i$ over the full common measured interval covered by all models, ending at $198~\mathrm{min}$ ($11{,}880~\mathrm{s}$), encompassing the power trip, the calibration window ($0$--$150~\mathrm{min}$) and the out-of-window temporal extrapolation interval ($150$--$198~\mathrm{min}$). $\mathcal{S}=1$ corresponds to an average deviation equal to the experimental uncertainty.

\section{Results and discussion}
\label{sec:results}

\subsection{Surrogate-model validation}
\label{sec:res_emulator}
\begin{figure}[H]
\centering
\includegraphics[width=\linewidth]{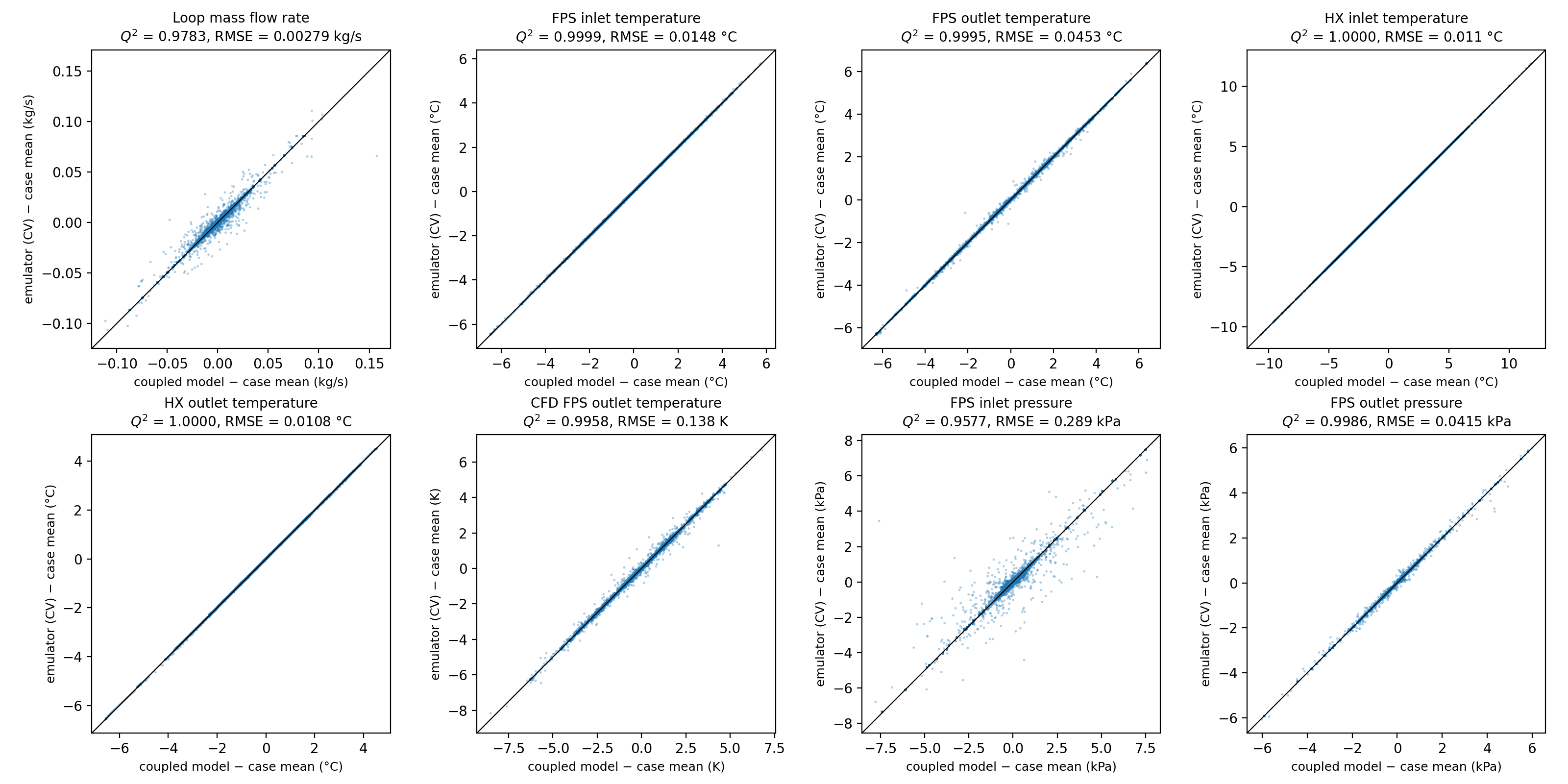}
\caption{Eight-fold cross-validated surrogate predictions versus coupled simulations for the emulated outputs of Table~\ref{tab:emulator} (deviations from the across-case mean at each time).}
\label{fig:cv}
\end{figure}

Table~\ref{tab:emulator} summarises the eight-fold cross-validation on the $N_{\mathrm{tr}}=81$ coupled training transients. All four loop temperature channels are reproduced with $Q^2\ge0.9995$ and root-mean-square errors of $0.01$--$0.05~^\circ\mathrm{C}$, about two orders of magnitude below the experimental uncertainty ($\approx2$--$3~^\circ\mathrm{C}$). The CFD-resolved FPS outlet temperature is predicted with $Q^2=0.996$ (RMSE $0.14~\mathrm{K}$). The empirical coverage of the nominal 95\% prediction intervals lies between $0.91$ and $0.99$, and between $0.91$ and $0.96$ for the temperature channels (Fig.~\ref{fig:cv}). Although a degree-two polynomial achieves comparable point-prediction $Q^2$ within the design region, the PCA--GPR surrogate model additionally provides the pointwise predictive uncertainty required for forward uncertainty propagation.

\begin{table}[H]
\centering
\caption{Eight-fold cross-validation of the PCA--GPR surrogate model on 81 coupled transients. $L_o$: retained modes; $\sigma_{\mathrm{case}}$: mean across-case standard deviation of the training data.}
\label{tab:emulator}
\small
\resizebox{\linewidth}{!}{%
\begin{tabular}{lcccccc}
\toprule
Output & $L_o$ & $Q^2$ (PCA--GPR) & $Q^2$ (quadratic) & RMSE & 95\% coverage & $\sigma_{\mathrm{case}}$ \\
\midrule
FPS inlet temperature ($^\circ$C)          & 4 & 0.99993 & 0.99991 & 0.015 & 0.95 & 1.72 \\
FPS outlet temperature ($^\circ$C)         & 7 & 0.99950 & 0.99957 & 0.045 & 0.96 & 2.02 \\
HX inlet temperature ($^\circ$C)           & 5 & 0.99998 & 0.99992 & 0.011 & 0.91 & 2.41 \\
HX outlet temperature ($^\circ$C)          & 4 & 0.99996 & 0.99996 & 0.011 & 0.94 & 1.61 \\
Mass flow rate (kg\,s$^{-1}$)              & 8 & 0.978   & 0.977   & 0.0028 & 0.98 & 0.016 \\
FPS inlet pressure (kPa)                   & 8 & 0.958   & 0.955   & 0.29  & 0.99 & 0.93 \\
FPS outlet pressure (kPa)                  & 7 & 0.9986  & 0.9984  & 0.042 & 0.99 & 0.76 \\
CFD outlet temperature (K)                 & 8 & 0.996   & 0.996   & 0.14  & 0.96 & 2.11 \\
\bottomrule
\end{tabular}}
\end{table}

\subsection{Posterior of the coupled model}
\label{sec:res_post}
\begin{figure}[H]
\centering
\includegraphics[width=0.9\linewidth]{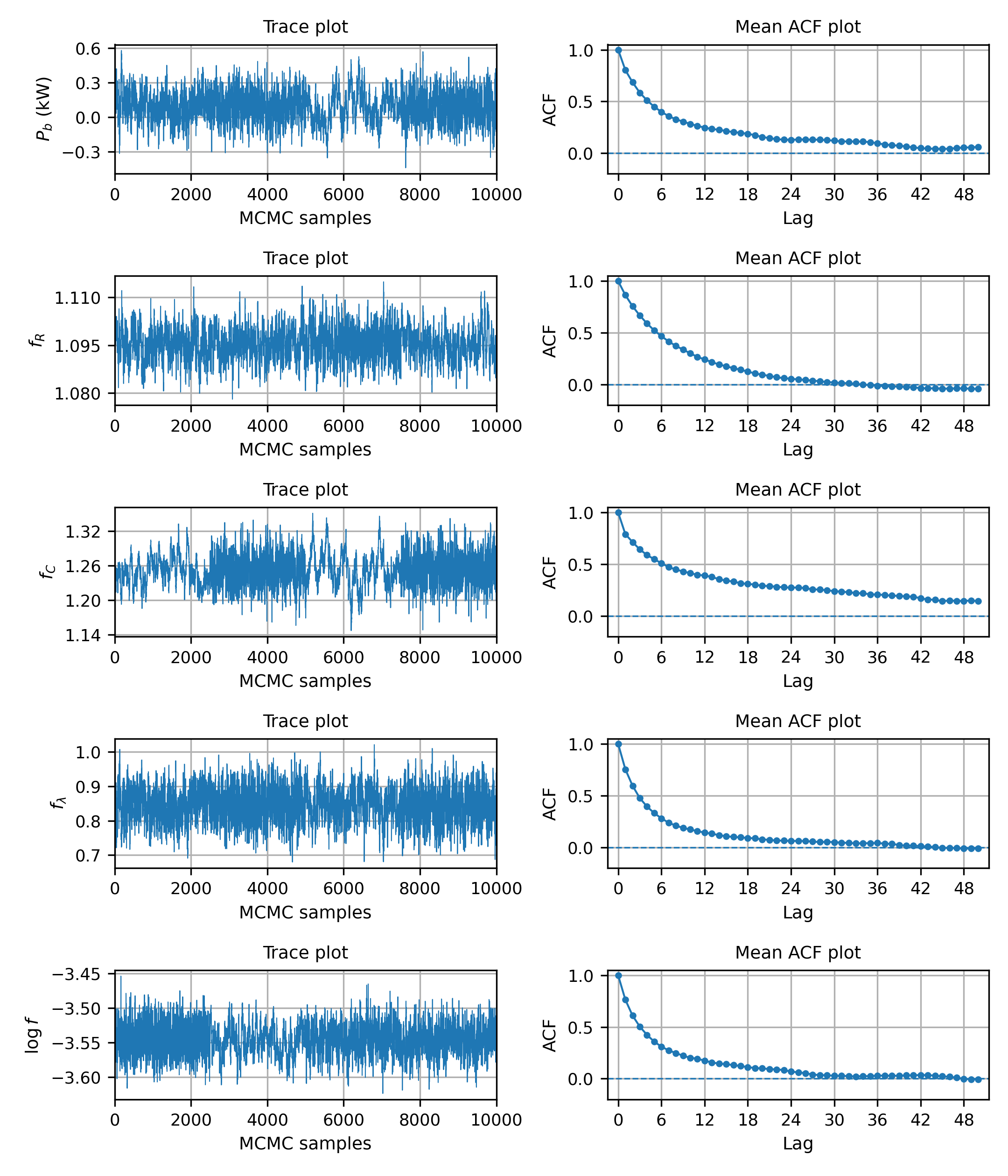}
\caption{Trace (left) and chain-averaged autocorrelation function (right) of the coupled-model posterior sampled with adjusted MCLMC: $2{,}500$ post-burn-in iterations of each of the four chains ($10{,}000$ draws, chains concatenated).}
\label{fig:trace}
\end{figure}

\begin{figure}[H]
\centering
\includegraphics[width=0.9\linewidth]{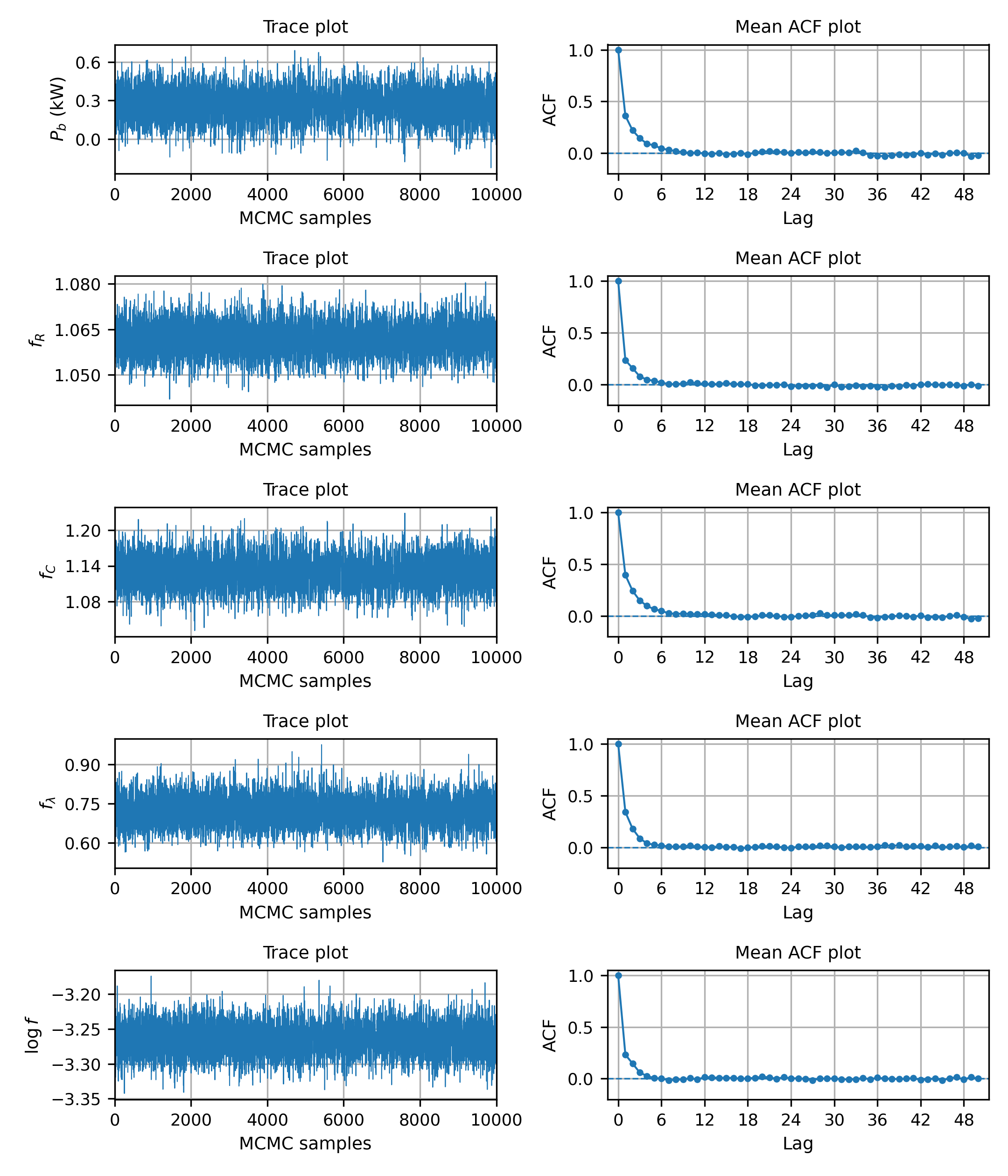}
\caption{Trace (left) and chain-averaged autocorrelation function (right) of the 1D-only surrogate posterior sampled with adjusted MCLMC: $2{,}500$ post-burn-in iterations of each of the four chains ($10{,}000$ draws, chains concatenated).}
\label{fig:trace1d}
\end{figure}

\begin{figure}[H]
\centering
\includegraphics[width=\linewidth]{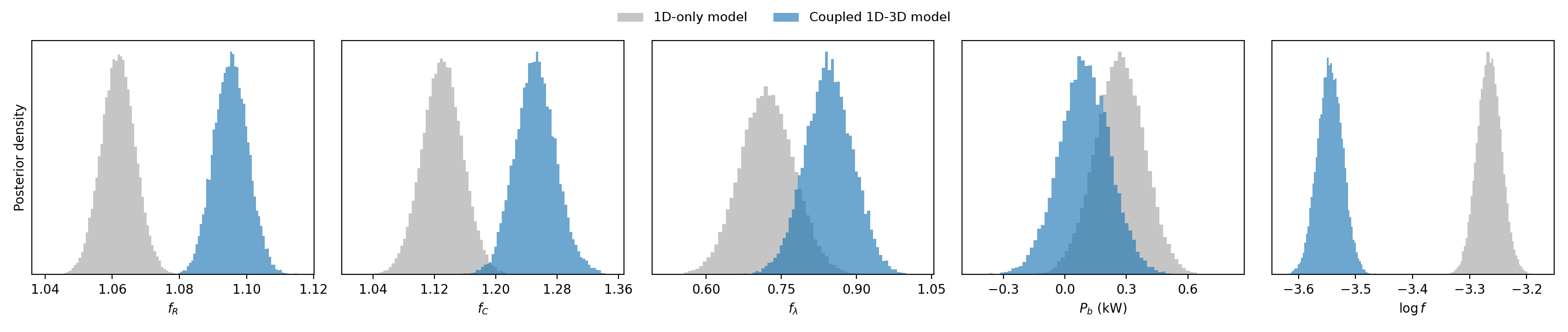}
\caption{Marginal posteriors of the 1D-only surrogate model (grey) and the coupled surrogate model (blue).}
\label{fig:posterior}
\end{figure}

With the surrogate model validated, the first question is whether resolving the FPS in three dimensions changes what the measurements imply for the parameters. The four MCLMC chains converge in about one minute ($\Rhat\le1.006$, ESS $560$--$2{,}000$, acceptance rates $0.90$--$0.99$). Figure~\ref{fig:trace} shows the traces and the chain-averaged autocorrelation function. All five traces are stationary around a common level, with no drift and no offset between chains. The autocorrelation falls below $0.1$ within $16$--$20$ lags for $f_R$, $f_\lambda$ and $\log f$ and within $36$ lags for $P_b$; it decays most slowly for $f_C$ ($0.14$ at lag $50$), which is also the parameter with the smallest effective sample size. The corresponding diagnostics of the 1D-only surrogate posterior are shown in Fig.~\ref{fig:trace1d}. Its autocorrelation falls below $0.1$ within $3$--$4$ lags for all five parameters. Table~\ref{tab:posterior} and Fig.~\ref{fig:posterior} compare the posteriors of the 1D and coupled models. The coupled posterior favours larger flow-coefficient and thermal-capacitance factors than the 1D-only posterior. Their respective 90\% credible intervals are $[1.087,1.104]$ and $[1.053,1.070]$ for $f_R$, and $[1.209,1.297]$ and $[1.087,1.174]$ for $f_C$. The shifts of the posterior means of $f_R$ and $f_C$ between the two models, $0.033$ and $0.122$, are $6.6$ and $4.7$ times the corresponding standard deviations of the 1D posterior, while the correlation structure of the two posteriors is nearly unchanged (e.g.\ a correlation between $f_C$ and $P_b$ of $-0.70$ for the 1D and $-0.59$ for the coupled posterior). A posterior that is narrow under one model structure therefore does not bound the change in the inferred parameters that results from resolving a single component in three dimensions, which is the question posed in Section~\ref{sec:intro}. The intervals overlap partially for $f_\lambda$ and substantially for $P_b$, while the calibrated model-error scale $\log f$ decreases from $-3.266\pm0.021$ to $-3.545\pm0.022$ ($f\approx 0.038$ to $0.029$). These differences are consistent with a calibration shift and a reduced structural discrepancy when the 3D CHT physics of the FPS is resolved. At the coupled posterior mean, $f\approx0.029$ corresponds to a model-error standard deviation of about $8~^\circ\mathrm{C}$ for the final FPS outlet temperature ($261~^\circ\mathrm{C}$), $13~^\circ\mathrm{C}$ at its peak ($448~^\circ\mathrm{C}$) and $0.03~\mathrm{kg\,s^{-1}}$ for the final mass flow rate. Because $f$ is defined relative to the responses expressed in $^\circ\mathrm{C}$ and $\mathrm{kg\,s^{-1}}$, it is regarded as an equivalent scale rather than a physical error fraction. The accuracy of the surrogate model at the posterior is independently verified by full coupled 1D--3D replays at the posterior mean and at the 5\%, 10\%, 90\% and 95\% quantile states in Section~\ref{sec:res_3d} (Fig.~\ref{fig:replay_emulator}), where full coupled runs agree with the surrogate model to within $0.14~\mathrm{K}$ (RMS) in the FPS and HX temperatures, to within $0.44~\mathrm{K}$ (RMS) in the 3D outlet temperature and, at the posterior mean, to within $0.001$ in $\mathcal{S}$. Because the likelihood of Eq.~\eqref{eq:loglik} treats the $0.5$-min observations as conditionally independent without an explicit temporal correlation structure, the resulting posterior intervals should be interpreted conditionally on this observation model. Thinning the observation grid of the likelihood from $0.5$ to $1$ and $2$~min, which reduces the effect of the correlation between successive residuals, inflates the posterior standard deviations approximately by the square root of the thinning factor but leaves the posterior means nearly unchanged; at $2$~min the shifts of $f_R$ and $f_C$ still amount to at least $2.8$ and $2.1$ standard deviations of the 1D posterior.

\begin{table}[H]
\centering
\small

\caption{Posterior means and standard deviations for the 1D-only surrogate model and the coupled surrogate model.}
\label{tab:posterior}
\begin{tabular}{lcc}
\toprule
Parameter & 1D-only & Coupled \\
\midrule
$f_R$       & $1.062\pm0.005$ & $1.095\pm0.005$ \\
$f_C$       & $1.130\pm0.026$ & $1.252\pm0.027$ \\
$f_\lambda$ & $0.722\pm0.054$ & $0.845\pm0.048$ \\
$P_b$ (kW)  & $0.267\pm0.120$ & $0.096\pm0.125$ \\
$\log f$    & $-3.266\pm0.021$ & $-3.545\pm0.022$ \\
\bottomrule
\end{tabular}
\end{table}

\subsection{Posterior-predictive uncertainty}
\label{sec:res_forward}
\begin{figure}[H]
\centering
\includegraphics[width=\linewidth]{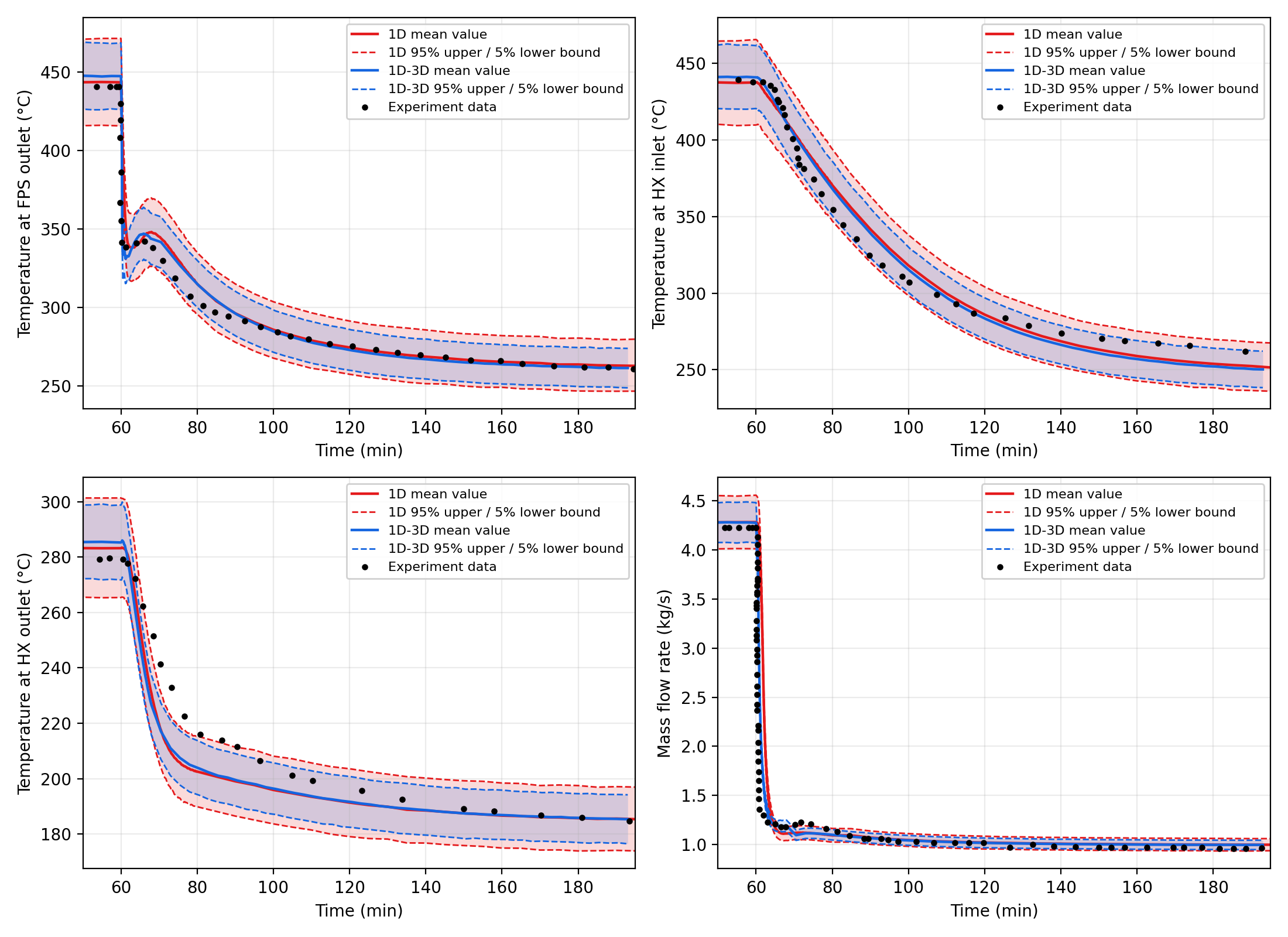}
\caption{Observed data (black points) together with the posterior-predictive mean (solid lines) and the 5th and 95th percentiles (dashed lines) of the 1D model (red) and of the coupled 1D--3D model (blue) for the temperatures at the FPS outlet (top left), HX inlet (top right) and HX outlet (bottom left) and the loop mass flow rate (bottom right). The predictive uncertainty is obtained by propagating the posterior of each model through that model, including the calibrated model error but not the measurement error. Both bands are obtained from the posteriors of Table~\ref{tab:posterior}.}
\label{fig:forward}
\end{figure}

The next question is how this shift propagates to the predicted transient. Figure~\ref{fig:forward} compares the posterior-predictive bands of the 1D and coupled models with the Test~3 measurements. The bands are obtained by propagating $8{,}000$ posterior draws of each model and adding the calibrated model error to each trajectory, with both models evaluated on the same $0.5$-min grid. The coupled bands also include the surrogate uncertainty.

Both models reproduce the course of the transient in all four channels: the drop of the FPS outlet temperature at the trip, the gradual cooldown of the loop and the coast-down of the mass flow rate from about $4.2$ to $1.0~\mathrm{kg\,s^{-1}}$. The measurements lie within the 5th--95th percentile bands for most of the transient. Of the four channels shown, the FPS outlet temperature (top left) is not used in the calibration and is discussed separately as a cross-validation in Section~\ref{sec:res_xval}. For the calibrated mass flow rate, the two models agree before the trip, and the coupled model follows the rapid coast-down after the trip more closely, in line with its $44\%$ lower mass-flow RMSE (Section~\ref{sec:res_compare}). The HX temperatures, which are not resolved by the CFD domain, are almost identical in the two models. During the first $20$~min after the trip the measured HX outlet temperature decreases more slowly than predicted by either model, which points to the 1D representation of the HX. Between $70$ and $120$~min, where both models reproduce the mass flow rate with an RMSE of about $0.04~\mathrm{kg\,s^{-1}}$, they overpredict the temperature drop across the HX by about $20$~K ($22$~K for the 1D and $19$~K for the coupled model), with the inlet too warm and the outlet too cold; at a matched flow rate this corresponds to an overpredicted HX heat duty.

The coupled bands are narrower than the 1D bands. Over $50$--$195$~min, the mean half-width of the mass-flow band decreases from $0.083$ to $0.062~\mathrm{kg\,s^{-1}}$, consistent with the smaller calibrated model-error scale of the coupled model ($f\approx0.029$ against $0.038$, Section~\ref{sec:res_post}); in both models the model-error term accounts for more than $98\%$ of the predictive variance, so that the narrowing reflects the smaller structural discrepancy rather than a smaller parametric uncertainty.

\subsection{Sensitivity of the coupled predictions}
\label{sec:res_sens}
\begin{figure}[H]
\centering
\includegraphics[width=\linewidth]{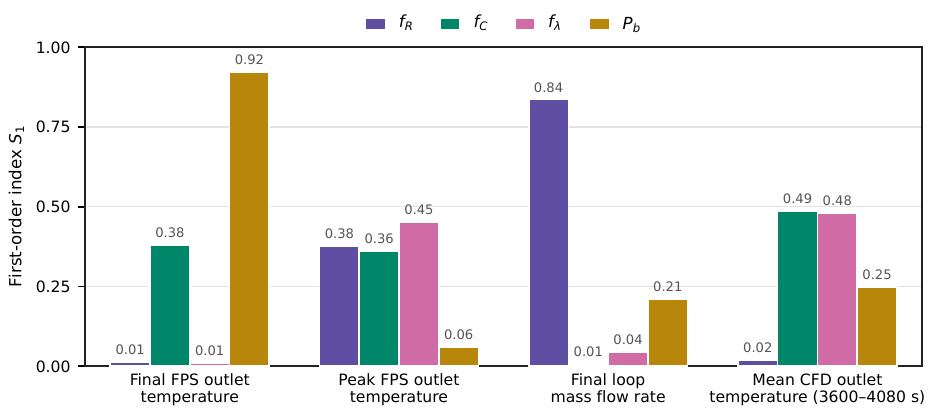}
\caption{First-order sensitivity indices $S_1$ of the coupled-model predictions with respect to the four calibrated parameters, estimated from the coupled posterior for the surrogate-model prediction without the model-error term. Because the posterior parameters are correlated, the indices of one output need not sum to one.}
\label{fig:sens}
\end{figure}

The first-order sensitivity indices of the coupled posterior show which parameters control the predictions of Section~\ref{sec:res_forward} (Fig.~\ref{fig:sens}); they refer to the parametric part of the prediction, without the model-error term that dominates the width of the bands. The final FPS outlet temperature is controlled mainly by $P_b$ ($S_1=0.92$), with a smaller contribution from $f_C$ ($S_1=0.38$), and the final mass flow rate mainly by $f_R$ ($S_1=0.84$). The peak outlet temperature and the CFD-resolved outlet temperature during the trip depend jointly on $f_C$ and $f_\lambda$ ($S_1=0.36$ and $0.45$ for the peak, $0.49$ and $0.48$ for the CFD outlet temperature) and, for the peak, also on $f_R$ ($S_1=0.38$). The long-term state after the transition to natural circulation is thus fixed by the heat balance and the loop hydraulics, whereas the temperatures during the trip depend on how fast heat is stored in the structures and removed through the HX, which is where the thermal inertia resolved by the coupled model enters.

\subsection{Predictive improvement over the 1D model}
\label{sec:res_compare}
The narrower bands of Section~\ref{sec:res_forward} do not by themselves show that the coupled model is closer to the measurements. Table~\ref{tab:compare} compares the posterior-predictive mean trajectories against the Test~3 measurements on identical time points encompassing the power trip. Relative to the 1D model, the coupled 1D--3D model reduces the normalised discrepancy $\mathcal{S}$ from $3.93$ to $3.51$ ($11\%$), lowers the mass-flow RMSE from $0.261$ to $0.145~\mathrm{kg\,s^{-1}}$ ($44\%$), and reduces the RMSE of the FPS outlet temperature, which is not used in the calibration, from $6.47$ to $5.51~^\circ\mathrm{C}$ ($15\%$; Section~\ref{sec:res_xval}), while the FPS inlet RMSE increases slightly from $4.02$ to $4.32~^\circ\mathrm{C}$. Both HX temperature errors change by less than $0.12~^\circ\mathrm{C}$ (remaining near $9~^\circ\mathrm{C}$), as expected, since the CFD domain replaces only the FPS while the HX keeps its 1D double-wall powder-gap representation. The coupling therefore improves the FPS heat transfer and the loop hydraulics but leaves the structural discrepancy of the HX unchanged. At the coupled posterior mean, the full coupled replay gives $\mathcal{S}=3.511$ against $3.512$ from the surrogate model (Section~\ref{sec:res_3d}). 

\begin{table}[H]
\centering
\caption{Channel RMSE and normalised discrepancy of posterior-predictive mean trajectories on the common experimental time grid. The FPS inlet temperature, not shown in Fig.~\ref{fig:forward}, is included for completeness.}
\label{tab:compare}
\small
\resizebox{\linewidth}{!}{%
\begin{tabular}{lcccccc}
\toprule
 & FPS out & FPS in & HX in & HX out & $\dot m$ & $\mathcal{S}$ \\
 & ($^\circ$C) & ($^\circ$C) & ($^\circ$C) & ($^\circ$C) & (kg\,s$^{-1}$) & \\
\midrule
1D model & 6.47 & 4.02 & 9.44 & 8.66 & 0.261 & 3.93 \\
Coupled 1D--3D & 5.51 & 4.32 & 9.54 & 8.77 & 0.145 & 3.51 \\
\bottomrule
\end{tabular}}
\end{table}

Part of this improvement could come from the different parameter values of the two posteriors rather than from the 3D representation itself. To separate the two effects, both models were also evaluated with the same parameter samples, first those of the 1D posterior and then those of the coupled posterior (Table~\ref{tab:cross}); within each block of the table only the representation of the FPS changes. At either parameter set, the coupled model reduces the mass-flow RMSE by $46\%$ and the FPS outlet RMSE by $15\%$, which is at least as large as the reduction between the two calibrated models in Table~\ref{tab:compare} ($44\%$ and $15\%$). The 3D representation thus accounts for the entire improvement of these two outputs. For $\mathcal{S}$, the reduction at fixed parameters is $5$--$9\%$, which is $50\%$ and $81\%$ of the total reduction of $11\%$ at the two parameter sets, or about two thirds on average; the remainder follows from the recalibrated parameters. For the coupled model, recalibration lowers $\mathcal{S}$ from $3.72$ to $3.51$ while the mass-flow and FPS outlet errors increase slightly (from $0.140$ to $0.145~\mathrm{kg\,s^{-1}}$ and from $5.47$ to $5.51~^\circ\mathrm{C}$), since the calibration balances the relative errors of the calibration channels rather than minimising any single error. The improvement is concentrated in the period in which the CFD exchange begins: between $59.5$ and $70$~min, which contains the trip and the coast-down of the flow, the coupled model reduces $\mathcal{S}$ from $8.79$ to $5.91$ and the mass-flow RMSE from $0.97$ to $0.53~\mathrm{kg\,s^{-1}}$, and the reduction is of the same size at fixed parameters.

\begin{table}[H]
\centering
\caption{Effect of the 3D representation of the FPS at fixed parameters. Within each block, both models are evaluated with the posterior samples of the same calibration (posterior-predictive mean), so that only the representation of the FPS changes; the third row gives the relative change. Time grid as in Table~\ref{tab:compare}.}
\label{tab:cross}
\small
\begin{tabular}{llccc}
\toprule
Posterior & Model & $\mathcal{S}$ & \multicolumn{2}{c}{RMSE} \\
\cmidrule(lr){4-5}
 & & & Mass flow & FPS outlet \\
 & & & (kg\,s$^{-1}$) & ($^\circ$C) \\
\midrule
1D      & 1D model             & $3.93$ & $0.261$ & $6.47$ \\
        & Coupled 1D--3D model & $3.72$ & $0.140$ & $5.47$ \\
        & \textit{Change}      & $-5\%$ & $-46\%$ & $-15\%$ \\
\midrule
Coupled & 1D model             & $3.85$ & $0.271$ & $6.50$ \\
        & Coupled 1D--3D model & $3.51$ & $0.145$ & $5.51$ \\
        & \textit{Change}      & $-9\%$ & $-46\%$ & $-15\%$ \\
\bottomrule
\end{tabular}
\end{table}

\subsection{Cross-validation on the FPS outlet temperature}
\label{sec:res_xval}
\begin{figure}[H]
\centering
\includegraphics[width=\linewidth]{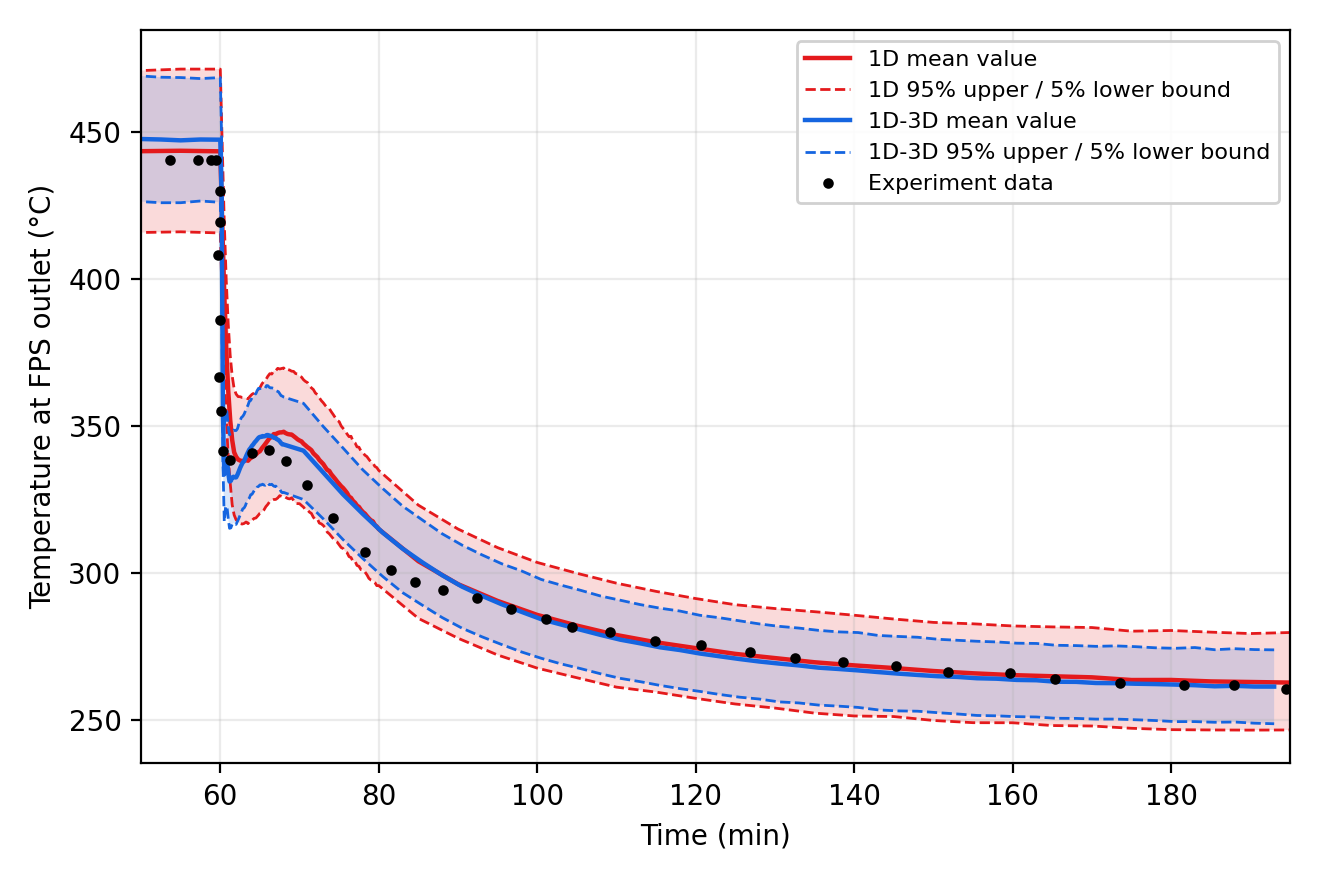}
\caption{Cross-validation on the FPS outlet temperature, which is not used in the calibration: posterior-predictive FPS outlet temperature of the 1D model (red) and of the coupled 1D--3D model (blue): mean (solid lines), 5th and 95th percentiles (dashed lines) and measurements (black points). Both bands include the calibrated model error and are obtained from the posteriors of Table~\ref{tab:posterior}.}
\label{fig:hsout}
\end{figure}

The FPS outlet temperature is not used in the calibration of either model, so its prediction provides a cross-validation of the calibrated posteriors against data that did not inform them (Fig.~\ref{fig:hsout}). It is also the measured channel most directly affected by the representation of the FPS. Before the trip both models are close to the measured outlet temperature. After the trip the coupled model reproduces the timing of the minimum of the outlet temperature ($61.2$~min, measured $61.2$~min) and of the subsequent rebound peak ($66.0$~min, measured $66.2$~min), which the 1D model reaches about $1.5$ and $2$~min later; both models overpredict the magnitude of the rebound. Between about $70$ and $90$~min both models lie slightly above the measured values, and after about $100$~min both follow the natural-circulation cooldown closely. Over the whole transient the coupled model reduces the RMSE of this channel from $6.47$ to $5.51~^\circ\mathrm{C}$ ($15\%$). At nearly the same coverage of the measurements by the 5th--95th percentile band ($85\%$ for the coupled and $87\%$ for the 1D model), the coupled band is $25\%$ narrower, with a mean half-width of $14.0$ instead of $18.5~^\circ\mathrm{C}$ over $50$--$195$~min, which follows from the smaller model-error scale of the coupled model (Section~\ref{sec:res_forward}). Because these data were not used in the calibration, the improvement provides additional evidence that resolving the FPS in three dimensions improves the predictions of the calibrated model beyond the data used to calibrate it.

\subsection{Replay verification and 3D fields at posterior states}
\label{sec:res_3d}
\begin{figure}[H]
\centering
\includegraphics[width=0.8\linewidth]{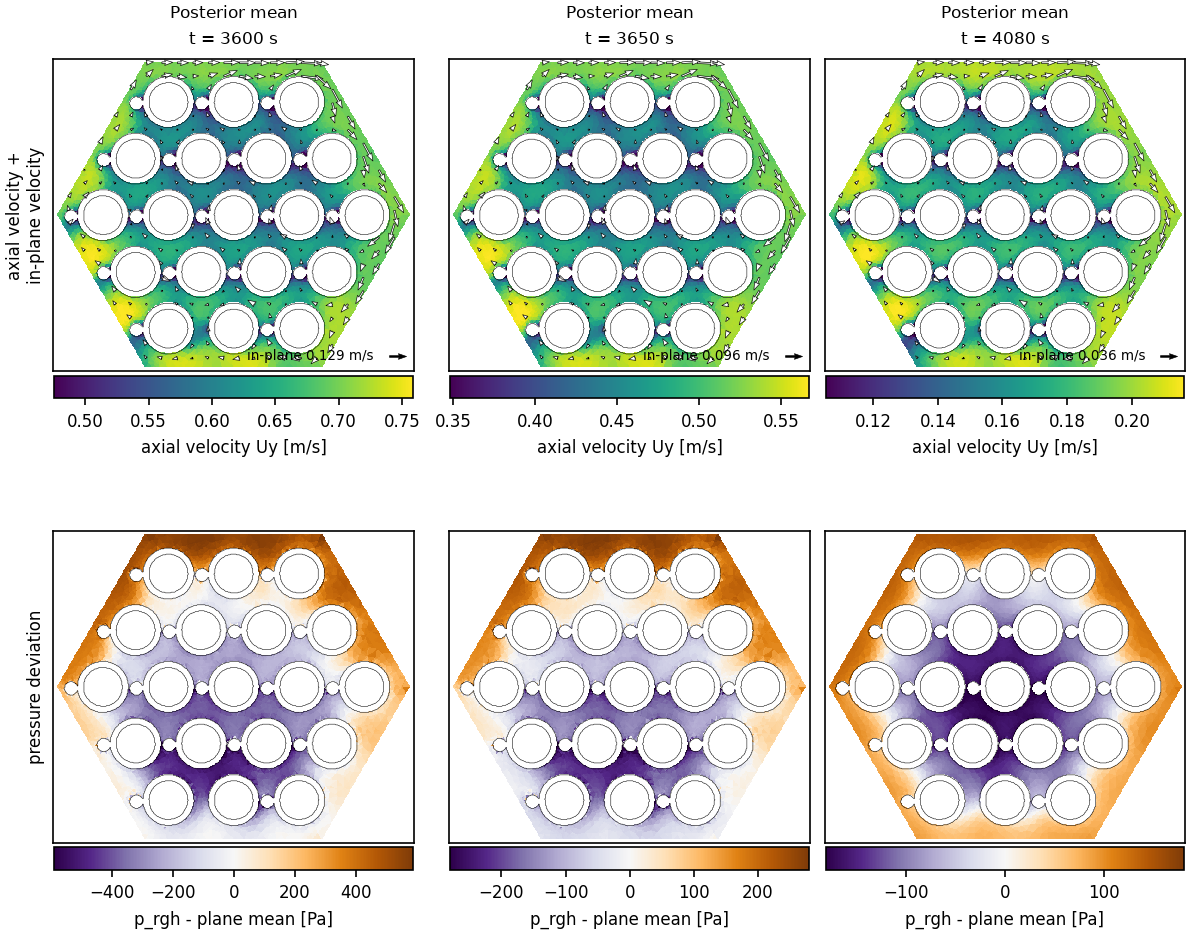}
\caption{Axial velocity with in-plane velocity vectors (top) and $p_{\mathrm{rgh}}$ relative to its section mean (bottom) in the middle of the heated section ($y=0.915$~m) for the posterior mean, before the trip ($t=3600$~s), shortly after it ($t=3650$~s) and at the end of the 3D transition analysis window ($t=4080$~s).}
\label{fig:replay_flow}
\end{figure}

The loop measurements are section averages: they show neither how the temperature is distributed inside the bundle nor whether the surrogate model remains accurate away from its training points. Five posterior-representative states were therefore replayed with the full two-way coupled Flownex SE--OpenFOAM model: the posterior mean and the tail points at which all four physical parameters take their 5\%, 10\%, 90\% and 95\% posterior quantiles (q5, q10, q90, q95). None of these states is a training point, so that the replays serve as an independent verification of the PCA--GPR surrogate model against full coupled 1D--3D simulations across the posterior, including its tails. Each replay covers the full transient to $200$~min with the experimental $3600$--$3610~\mathrm{s}$ power schedule; times after the trip are counted from the end of the power reduction ($t=3610~\mathrm{s}$). The 3D fields below are shown for the posterior mean and for the q5 and q95 states; the flow field of Fig.~\ref{fig:replay_flow} is shown for the posterior mean.

\begin{figure}[H]
\centering
\begin{subfigure}[t]{0.78\linewidth}
\centering
\includegraphics[width=\linewidth]{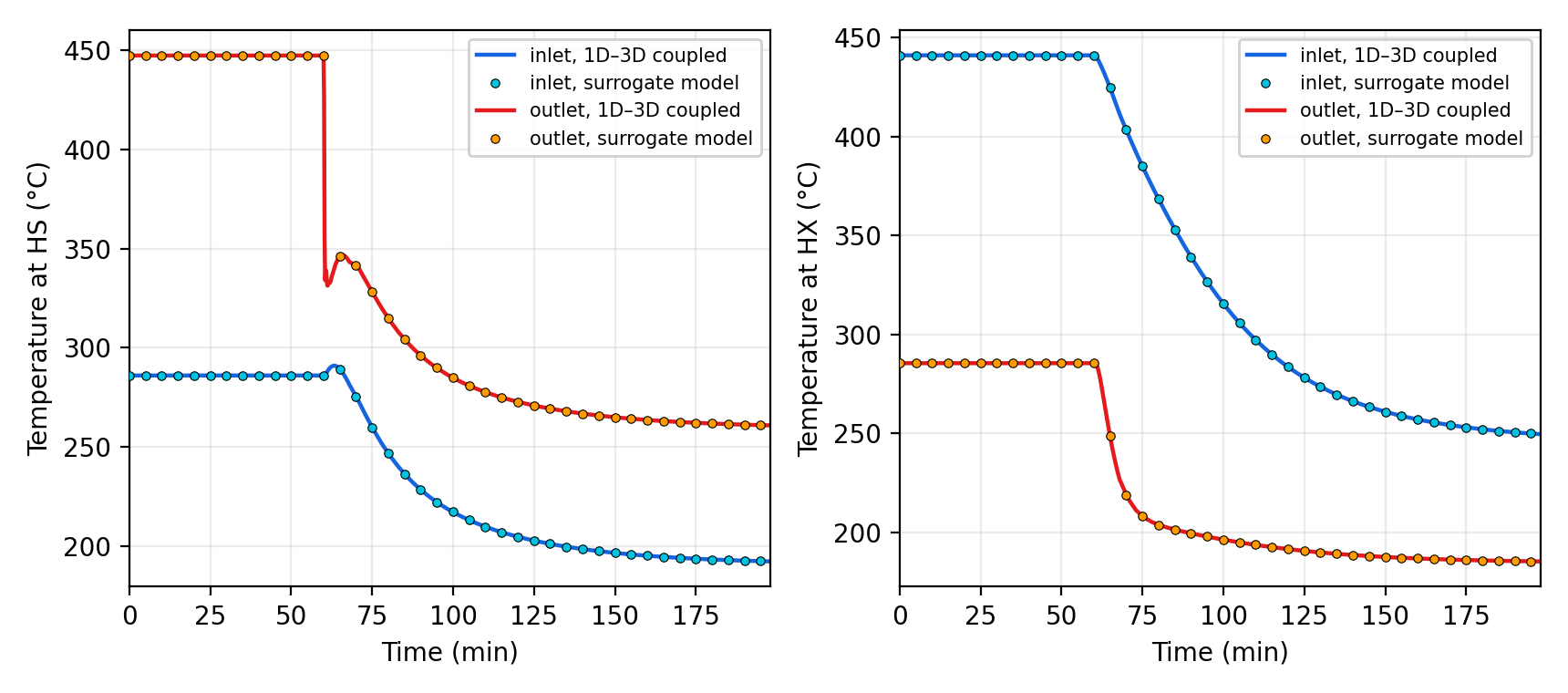}
\caption{Posterior mean.}
\end{subfigure}

\vspace{1mm}
\begin{subfigure}[t]{0.78\linewidth}
\centering
\includegraphics[width=\linewidth]{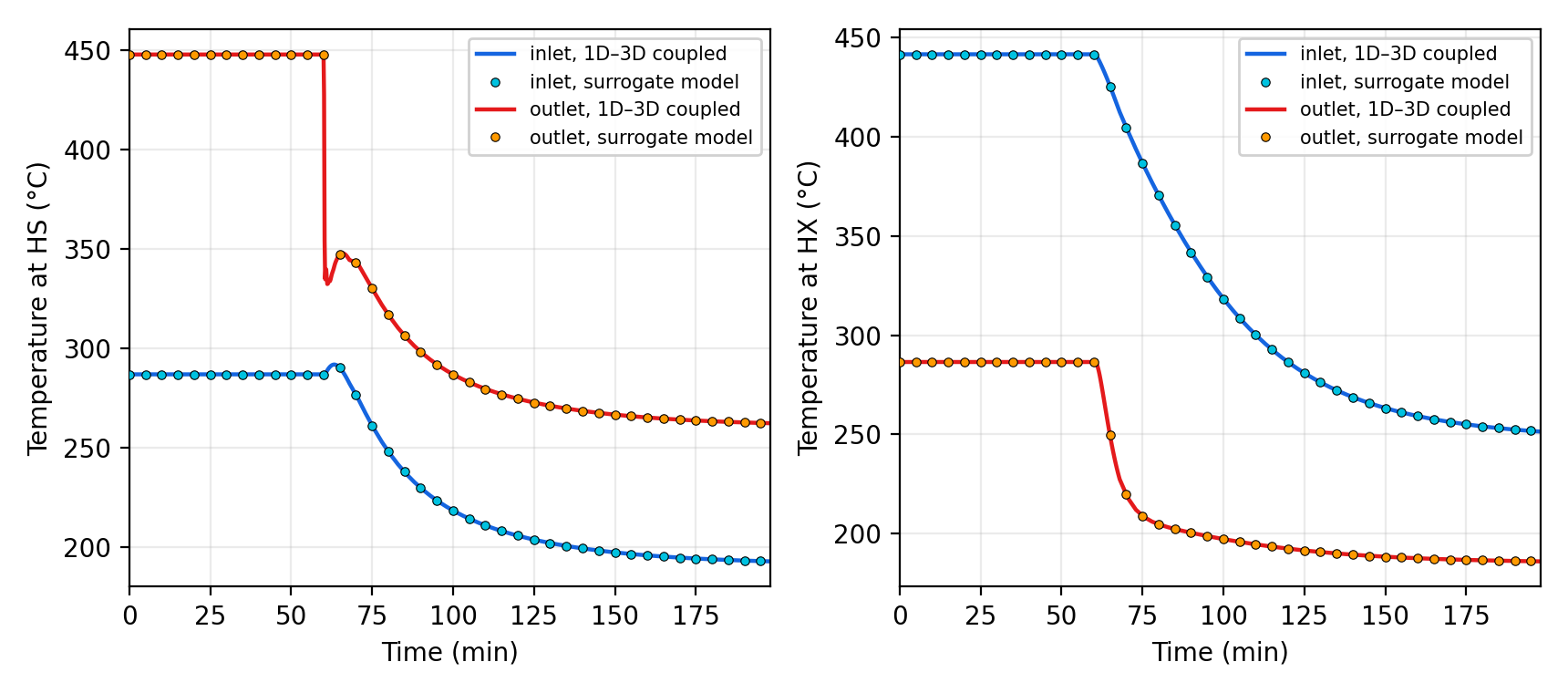}
\caption{95\% posterior quantile state (q95).}
\end{subfigure}

\vspace{1mm}
\begin{subfigure}[t]{0.78\linewidth}
\centering
\includegraphics[width=\linewidth]{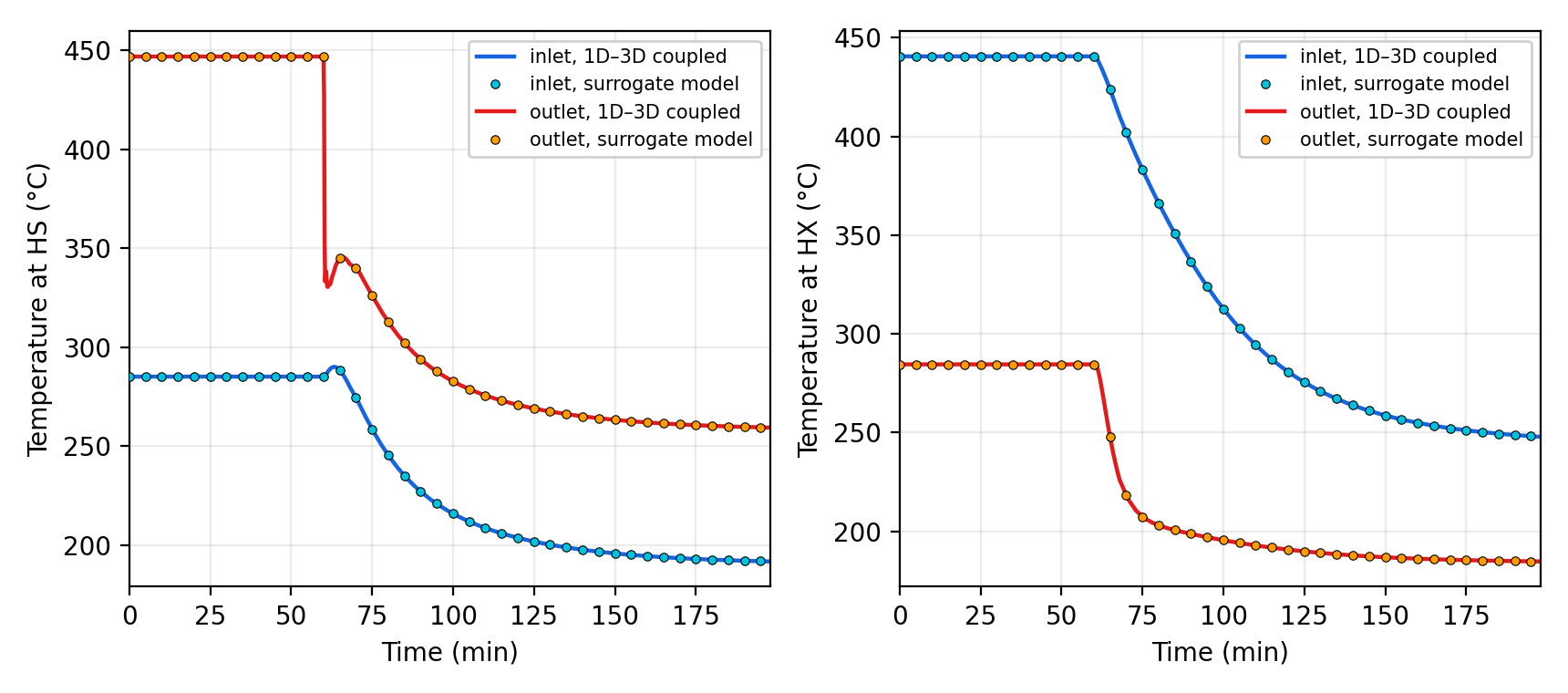}
\caption{5\% posterior quantile state (q5).}
\end{subfigure}
\caption{Independent verification of the surrogate model against full two-way coupled Flownex SE--OpenFOAM replays over the whole transient. In each panel, left: FPS inlet and outlet temperature; right: HX inlet and outlet temperature. Lines: Flownex SE record of the 1D--3D coupled run; dots: surrogate-model prediction at the same parameter point (the surrogate-model points are thinned to one point per $5$~min).}
\label{fig:replay_emulator}
\end{figure}

Figure~\ref{fig:replay_emulator} compares the FPS and HX inlet and outlet temperatures recorded by Flownex SE in the full coupled replays with the surrogate-model predictions at the same parameter points, for the posterior mean and the 95\% and 5\% posterior-quantile states. The replays at the 10\% and 90\% states are shown in Appendix~\ref{app:replay} (Fig.~\ref{fig:replay_q10_q90}). Over the whole transient the coupled trajectories closely track the surrogate model in all five replays: the RMS difference is at most $0.14~\mathrm{K}$ for the four loop temperatures (largest pointwise difference below $0.7~\mathrm{K}$), at most $0.01~\mathrm{kg\,s^{-1}}$ for the loop mass flow, and between $0.37$ and $0.44~\mathrm{K}$ for the 3D CFD-resolved FPS outlet temperature. At the posterior mean, the full coupled replay and the surrogate model agree equally well with the experiment ($\mathcal{S}=3.511$ and $3.512$, respectively). The replays thus confirm by an independent route that the predictive mean of the PCA--GPR surrogate model, on which Sections~\ref{sec:res_post}--\ref{sec:res_xval} rely, remains accurate at the posterior states tested, including the tail states.

\begin{figure}[H]
\centering
\includegraphics[width=\linewidth]{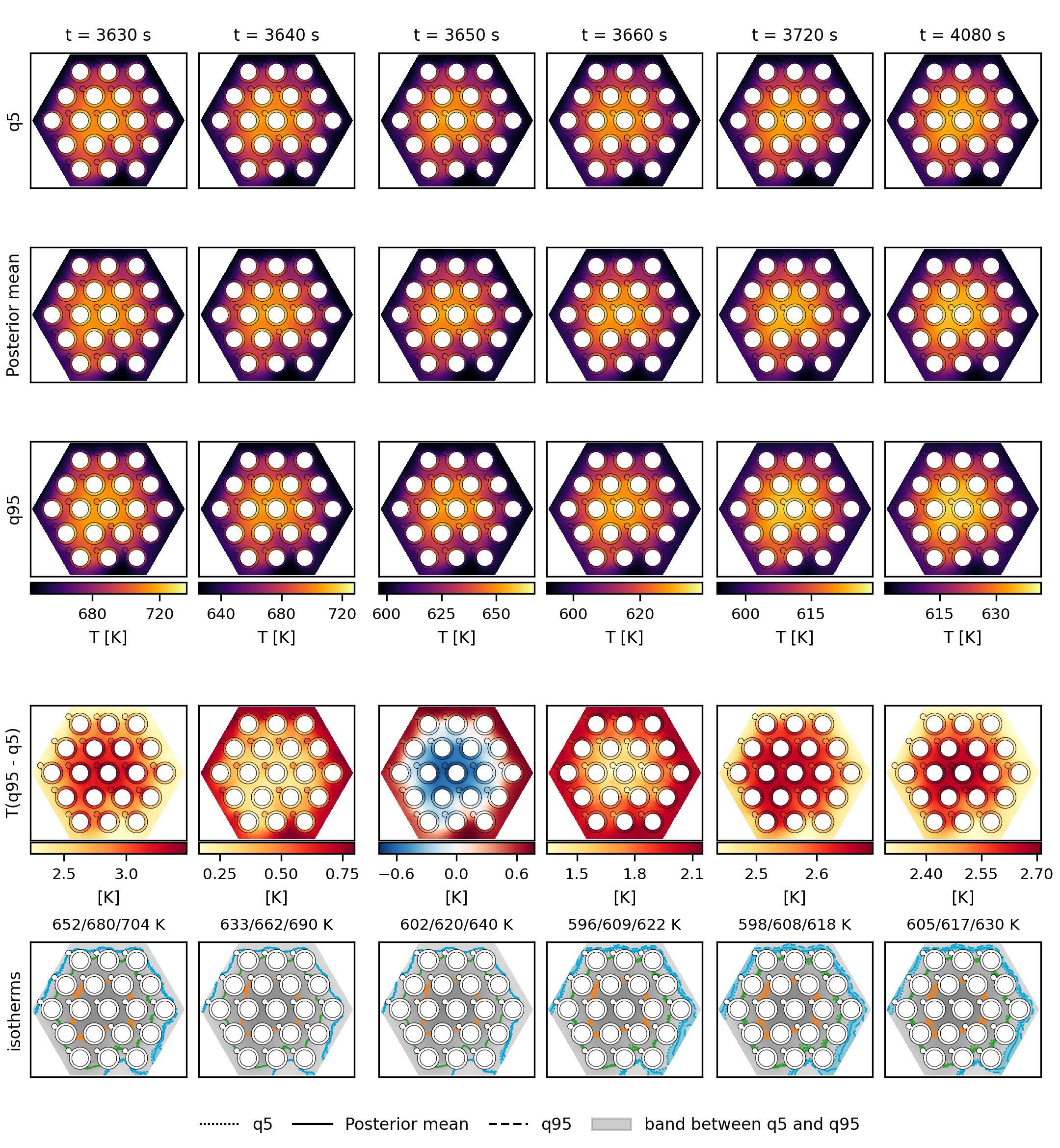}
\caption{Temperature near the exit of the heated section ($y=1.203$~m) at six times after the power trip ($20$--$470$~s after the power reduction at $3610~\mathrm{s}$). Rows one to three: 5\% quantile state (q5), posterior mean and 95\% quantile state (q95). Fourth row: difference between the two quantile states, $T_{\mathrm{q95}}-T_{\mathrm{q5}}$. Bottom row: coolant isotherms of the three states at the temperatures given above each panel, with the band between q5 and q95 shaded.}
\label{fig:replay_exit}
\end{figure}

Near the exit of the heated section  the 3D solution resolves a temperature distribution that the 1D node reduces to a single value (Fig.~\ref{fig:replay_exit}, Table~\ref{tab:replay_h98}). At the end of the window in which the power is reduced ($t=3610~\mathrm{s}$) the coolant temperature in this section varies by $120$~K, with the hottest coolant in the central sub-channels and the coldest along the corner and edge sub-channels of the hexagonal wrapper, and the peak cladding/wire temperature is $809$~K, $94$~K above the section-averaged coolant temperature. The section then cools rapidly: forty seconds after the trip the mean coolant temperature has dropped by about $96$~K and the spread to $63$~K, and at $t=4080~\mathrm{s}$ the spread is still $37$~K and the solid--coolant difference $25$~K.

\begin{table}[H]
\centering
\caption{Coolant and solid temperatures near the heated-section exit ($y=1.203$~m, $20$~mm upstream of the end of the heated length) of the replay at the posterior mean. Spread: maximum minus minimum coolant temperature in the section.}
\label{tab:replay_h98}
\small
\resizebox{\linewidth}{!}{%
\begin{tabular}{lccccc}
\toprule
$t$ (s) & Coolant mean (K) & Coolant spread (K) & Solid mean (K) & Solid peak (K) & Mean axial velocity (m\,s$^{-1}$) \\
\midrule
3610 & 714.5 & 120.2 & 743.6 & 808.8 & 0.64\\
3650 & 618.6 & 63.4 & 630.9 & 666.9 & 0.49 \\
4080 & 615.8 & 36.7 & 621.8 & 640.5 & 0.18 \\
\bottomrule
\end{tabular}}
\end{table}

The difference between the posterior states changes this picture only marginally. The fourth row of Fig.~\ref{fig:replay_exit} shows the difference between the 95\% and 5\% quantile states, $T_{\mathrm{q95}}-T_{\mathrm{q5}}$, which is used here as a representative measure of the parametric sensitivity of the 3D field between two posterior states. Twenty seconds after the trip this difference is $2.7$~K on section average ($2.2$--$3.6$~K pointwise). It then falls below $1$~K in magnitude between $30$ and $40$~s after the trip, when the section-averaged difference is $0.5$ and $0.1$~K and the difference changes sign between the central and the peripheral sub-channels, and it returns to a nearly uniform $2.5$~K ($2.3$--$2.7$~K) from $110$~s after the trip until the end of the 3D transition analysis window ($t=4080~\mathrm{s}$). The coolant isotherms of the three states stay within a narrow band throughout. The difference between the two posterior states is therefore more than an order of magnitude smaller than the intrinsic sub-channel non-uniformity of $37$--$120$~K, which is the information a 1D representation of the FPS cannot provide.

\begin{figure}[H]
\centering
\includegraphics[width=\linewidth]{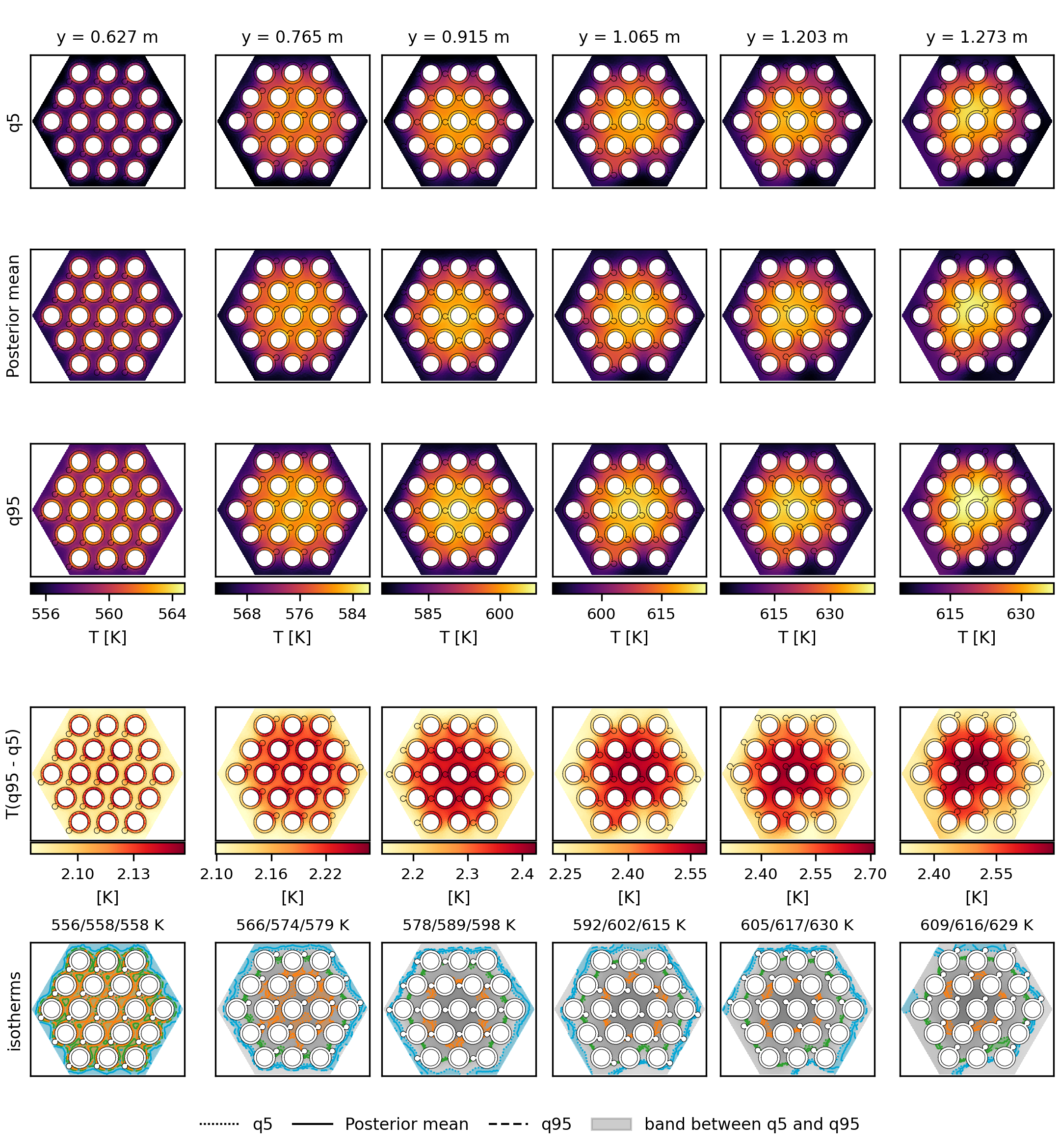}
\caption{Temperature in six cross-sections along the bundle at $t=4080~\mathrm{s}$. Rows one to three: 5\% quantile state (q5), posterior mean and 95\% quantile state (q95). Fourth row: $T_{\mathrm{q95}}-T_{\mathrm{q5}}$. Bottom row: coolant isotherms of the three states at the temperatures given above each panel, with the band between q5 and q95 shaded.}
\label{fig:replay_heights}
\end{figure}

Along the bundle the temperature field develops from a pin-dominated pattern at the start of the heated section, where the coolant is heated mainly in thin layers around the pins, to a hot core in the central sub-channels that persists downstream of the heated section (Fig.~\ref{fig:replay_heights}). The cross-sectional temperature distribution is not six-fold symmetric at any single elevation: because all 19 helical wire wraps are arranged in phase, they break the hexagonal lattice symmetry locally. On the wrapper faces where the wires protrude into the edge and corner gaps, local flow obstruction and solid conduction elevate the near-wall temperature, whereas the opposite faces---where the wires point away from the wrapper---form unobstructed cold-bypass channels that carry higher-velocity LBE. Across the six axial stations of Fig.~\ref{fig:replay_heights} ($y=0.627$--$1.273$~m, spanning $\approx 2.5$ helical wire pitches of $262$~mm), this cold peripheral region and the slight off-centre shift of the hot core rotate around the duct with the wire phase, lagging slightly behind it because of the peripheral swirl induced by the helical wires. At $t=4080~\mathrm{s}$ the cross-sectional temperature range grows from about $8$~K at $y=0.627$~m to about $28$~K in the middle and $37$~K at the end of the heated section. The difference between the q95 and q5 states is positive everywhere at this time and grows along the bundle, from $2.1$~K near the start of the heated section to $2.5$~K at its end and at the outlet; within each section it varies by less than $0.5$~K, with the largest values in the hot central sub-channels. Forty seconds after the trip the difference instead decreases along the bundle, from $1.9$~K near the start of the heated section to $0.1$~K at its end, whereas the range of the local differences within each section grows from $0.2$ to $1.6$~K; at the end of the heated section the range of the local differences, which change sign between the central and the peripheral sub-channels, is thus more than ten times their section average, which conceals them.

\begin{figure}[H]
\centering
\begin{subfigure}[t]{\linewidth}
\centering
\includegraphics[width=0.66\linewidth]{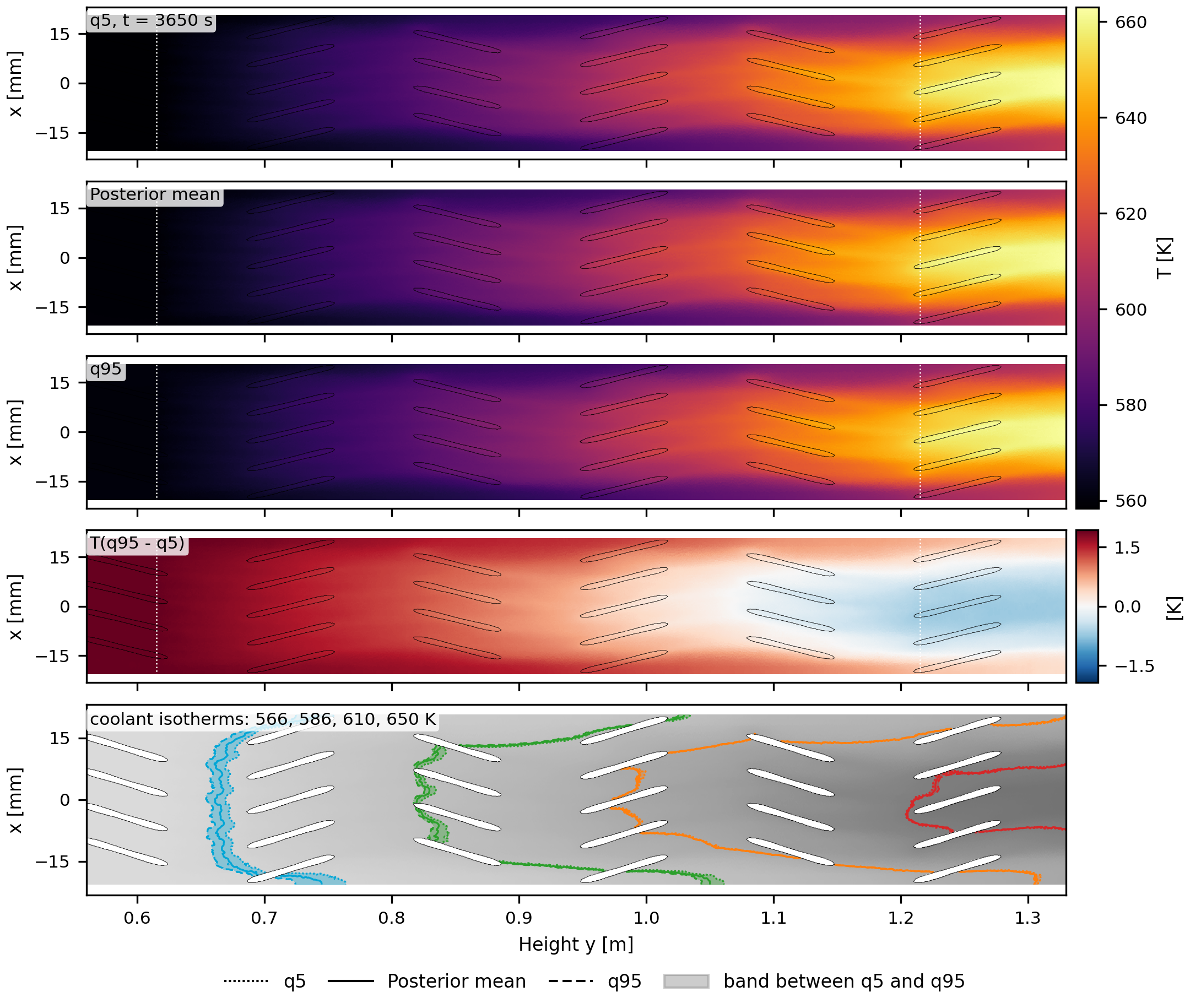}
\caption{$t=3650~\mathrm{s}$ ($40$~s after the power reduction).}
\end{subfigure}

\vspace{1mm}
\begin{subfigure}[t]{\linewidth}
\centering
\includegraphics[width=0.66\linewidth]{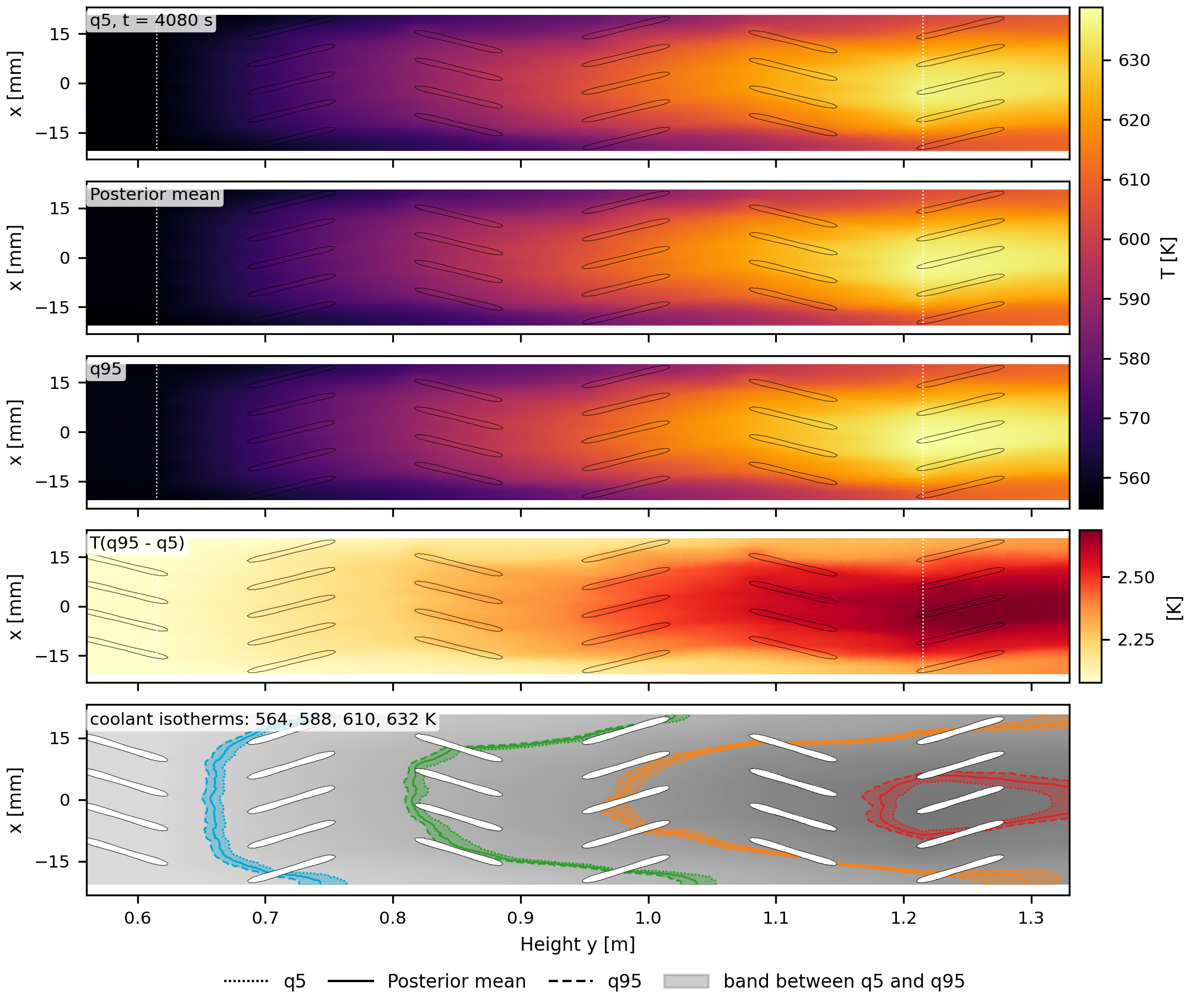}
\caption{$t=4080~\mathrm{s}$ (end of the 3D transition analysis window).}
\end{subfigure}
\caption{Temperature in the longitudinal row-gap plane $z=+3.64$~mm. In each panel, from top to bottom: 5\% quantile state (q5), posterior mean, 95\% quantile state (q95), their difference $T_{\mathrm{q95}}-T_{\mathrm{q5}}$, and coolant isotherms of the three states with the band between q5 and q95 shaded. The transverse scale is exaggerated; dotted lines mark the heated section.}
\label{fig:replay_gap}
\end{figure}

The longitudinal plane through the row gap between the central pin row and its neighbour (Fig.~\ref{fig:replay_gap}) shows the axial heating of the coolant along the heated section and the local effect of the wire wraps: the isotherms bend where they cross the wires, which reflects the secondary flow that the helical wires induce, and the hottest coolant remains in the centre of the gap downstream of the heated section. The isotherms of the three states lie within a narrow band. At $t=3650~\mathrm{s}$ the difference between the q95 and q5 states decreases along the heated section, from $1.9$~K at the inlet to slightly negative values (down to $-0.7$~K) in the hot core near the heated-section exit; at $t=4080~\mathrm{s}$ it is positive throughout and increases along the heated section from $2.1$ to $2.7$~K. Such distributions identify where local temperature peaks occur during the transient, which is relevant for the cladding temperature limits but not accessible from the 1D model.

These fields show three features that are not available from either the 1D model or the surrogate model. First, the difference between the posterior states of the local temperature is not a uniform offset. During the first minute after the trip, $T_{\mathrm{q95}}-T_{\mathrm{q5}}$ varies along the bundle and across the section and changes sign: at $t=3650~\mathrm{s}$ the q95 state is $1.9$~K warmer than the q5 state at the start of the heated section but up to about $0.7$~K colder in the hot central sub-channels at its end, where the peripheral sub-channels are still up to about $0.8$~K warmer (Figs.~\ref{fig:replay_exit} and~\ref{fig:replay_gap}). An uncertainty band on the 1D outlet temperature therefore cannot be transferred to local temperatures by adding a constant. Second, the quantity that matters most for the cladding limit is insensitive to the differences between the posterior states: the peak solid temperature, reached at the end of the power reduction, is essentially unchanged across all three states ($\approx 809$--$811$~K, with $808.8$~K near the heated-section exit for the posterior mean), whereas it exceeds the section-averaged coolant temperature by $94$~K. Third, from about $110$~s after the trip the difference settles into a smooth pattern that follows the temperature field itself, increasing from $2.1$~K at the inlet to $2.7$~K in the hot core, so that the local difference scales with the local heating of the coolant. In summary, the local temperature differences in this transient are governed mainly by the 3D sub-channel structure ($37$--$120$~K) and much less by the calibrated parameters (at most $3.6$~K). This information is available only when the FPS is resolved with CFD inside the coupled model.

Two mechanisms could produce the difference $T_{\mathrm{q95}}-T_{\mathrm{q5}}$, and they predict different spatial patterns. A uniform offset of the inlet temperature would shift all sub-channels by the same amount and preserve the sign of the difference. A change in the ratio of the heat transferred to the coolant to the mass flow rate would instead modify the difference in proportion to the local temperature rise, and could reverse its sign where the rise is largest. Forty seconds after the trip, the q95 state enters the bundle about $2$~K warmer than the q5 state, yet near the exit of the heated section the differences have opposite signs in the central and the peripheral sub-channels; from about $110$~s after the trip, the difference increases from $2.1$~K at the inlet to $2.7$~K in the hot core. Both observations follow the second mechanism. It arises because each quantile state sets all four parameters to the same marginal quantile, so that their effects on the FPS temperatures partly compensate each other and the q95 state is not uniformly warmer than the q5 state.

In the coupled model, the spatial pattern of $T_{\mathrm{q95}}-T_{\mathrm{q5}}$ can be traced to the boundary conditions that the 1D model passes to the CFD domain. The q95 state enters the bundle $1.9$--$2.1$~K warmer than the q5 state throughout the 3D transition analysis window, which sets the nearly uniform offset at the start of the heated section. Along the heated section this offset is modified by the coolant temperature rise, which scales with the ratio of the heat transferred to the coolant to the mass flow rate. During the flow coast-down the q95 state carries $1$--$2\%$ more flow ($1.9\%$ at the end of the power reduction and $1.1\%$ at $t=3650~\mathrm{s}$) as a consequence of its larger flow-coefficient factor $f_R$, while the heat transferred to the coolant in the FPS differs by $-3.1$ to $+2.2\%$ during the first $40$~s after the trip and is $0.3\%$ lower at $t=3650~\mathrm{s}$. At $t=3650~\mathrm{s}$ the temperature rise is therefore smaller in the q95 state, by an amount that, to first order, is proportional to the local rise. The reduction is largest in the hot central sub-channels, where at $t=3650~\mathrm{s}$ it exceeds the inlet offset and reverses the sign of the difference, and smallest in the cold peripheral sub-channels, which retain most of the inlet offset. Once natural circulation is established, the heat transferred to the coolant in the q95 state is $2.1\%$ higher and its flow $1.4\%$ higher, so that its temperature rise is about $0.7\%$ larger; over the $\approx60$~K rise along the heated section this adds $0.4$~K to the inlet offset, in agreement with the increase from $2.1$ to $2.5$~K in Fig.~\ref{fig:replay_heights}. The same balance holds before the trip, where $0.9\%$ more flow and $0.4\%$ more power reduce the $1.9$~K inlet offset to $1.1$~K at the FPS outlet. This first-order balance accounts for the sign and the ordering of the differences; during the first minute after the trip, the release of heat stored in the pins and structures adds to the heat input and delays the response of the central sub-channels, so that the magnitudes are only approximate in this period.

In the middle of the heated section the corner sub-channels initially carry a higher axial velocity than the inner sub-channels, and the wire wraps induce an in-plane (swirl) velocity whose section average is about $7\%$ of the mean axial velocity, both before the trip and at the end of the 3D transition analysis window ($t=4080~\mathrm{s}$, Fig.~\ref{fig:replay_flow}). The mean axial velocity near the heated-section exit falls from $0.64~\mathrm{m\,s^{-1}}$ at the end of the power reduction to $0.49$ and $0.18~\mathrm{m\,s^{-1}}$ at $t=3650$ and $4080~\mathrm{s}$.

Before the trip ($t=3600~\mathrm{s}$), the cross-plane $p_{\mathrm{rgh}}$ field displays a pronounced asymmetric gradient ($\approx\pm400~\mathrm{Pa}$) aligned with the wire-deflected cross-flow inertia; as the flow decelerates into natural circulation ($t=4080~\mathrm{s}$), inertial dynamic pressure drops by more than an order of magnitude and $p_{\mathrm{rgh}}$ reorganises into a nearly radially symmetric, buoyancy-dominated pattern with a lower-pressure hot core surrounded by a higher-pressure cold perimeter. At $t=4080~\mathrm{s}$ the cross-sectional variation of $p_{\mathrm{rgh}}$ is about $320$~Pa between the 1st and 99th percentiles, and the coolant temperature range in the same section is about $28$~K; with the temperature dependence of the LBE density ($\approx-1.3~\mathrm{kg\,m^{-3}\,K^{-1}}$), this temperature range corresponds over the $0.915$~m height to a hydrostatic pressure difference of about $330$~Pa, so that the variation of $p_{\mathrm{rgh}}$ at this time reflects mainly the cross-sectional density variation. These buoyancy-driven cross-sectional pressure gradients highlight local flow features that a 1D section-averaged model cannot resolve.

\subsection{Computational cost}
\label{sec:cost}

These results required $86$ coupled transients; the remaining question is how this number compares with sampling the coupled model directly. Table~\ref{tab:cost} compares the computational cost of the present framework with an order-of-magnitude estimate for sampling the two-way coupled 1D--3D model directly over the 60--120~min coupled transient. Direct MCMC on the coupled Flownex SE--OpenFOAM solver is too expensive to be run as an exact benchmark. Instead, the direct-sampling requirement is anchored to our previous gradient-free 1D calibration of the same test~\cite{YAO2026140531}, which required $7{,}000$ forward evaluations with ensemble slice sampling and a Bayesian-optimisation-informed initialisation. Let $t_{\mathrm{HF}}$ denote the cost of a single 60--120~min two-way coupled transient. Such a transient comprises $3.6\times10^{5}$ CFD steps of $0.01$~s, each taking about $5.9$~s of wall-clock time on 192 cores, so that $t_{\mathrm{HF}}\approx590$~h (about $25$ days), or about $1.13\times10^{5}$ core-hours. Direct sampling would therefore require about $7{,}000\,t_{\mathrm{HF}}$, or about $7.9\times10^{8}$ core-hours, whereas the $86$ coupled transients of the present framework require about $9.7\times10^{6}$ core-hours and, being mutually independent, can be run concurrently. Moreover, because successive MCMC generations depend on previous states, these coupled transients would translate into years of wall-clock time even if walkers were executed concurrently.

\begin{table}[H]
\centering
\caption{Order-of-magnitude computational cost comparison between direct sampling of the coupled 1D--3D model and the present differentiable-surrogate framework. $t_{\mathrm{HF}}$ denotes the cost of one two-way coupled transient over 60--120~min, about $590$~h of wall-clock time on 192 cores ($\approx1.13\times10^{5}$ core-hours).}
\label{tab:cost}
\small
\resizebox{\linewidth}{!}{%
\begin{tabular}{lccccc}
\toprule
Strategy & Coupled runs & Coupled window & Execution pattern & Cost per MCMC eval. & Online inference \\
\midrule
Direct coupled sampling (estimate)$^{\mathrm{a}}$ & $7{,}000$ & 60--120~min & Sequential generations & $t_{\mathrm{HF}}\approx25$~days (192 cores) & Prohibitive (years) \\
Present framework (training set) & $81$ & 60--120~min & Independent (parallel) & $\sim 10^{-4}$~s (workstation) & $\sim 1$~min (4-chain MCLMC) \\
Present framework (training + replays)$^{\mathrm{b}}$ & $86$ & 60--120~min & Independent (parallel) & $\sim 10^{-4}$~s (workstation) & $\sim 1$~min (4-chain MCLMC) \\
\bottomrule
\end{tabular}}
\vspace{2pt}
{\footnotesize $^{\mathrm{a}}$Evaluation count taken from the gradient-free 1D calibration~\cite{YAO2026140531}. $^{\mathrm{b}}$Includes the $81$ coupled training transients plus the five full coupled posterior replays (posterior mean, q5, q10, q90 and q95).}
\end{table}

Two features of the framework reduce this cost. First, replacing the coupled solver inside the sampler with the PCA--GPR surrogate model reduces each MCMC evaluation from about $25$ days on 192 cores to $\sim 10^{-4}~\mathrm{s}$ on a workstation (more than $10^{10}$-fold faster per call), which shortens the posterior sampling from years of sequential coupled runs to about one minute. Because the 1D-informed Gaussian-copula design concentrates the coupled runs in the region of non-negligible posterior probability, only $N_{\mathrm{tr}}=81$ coupled transients are needed to train the surrogate model, and $86$ runs in total including the five full coupled posterior replays. Relative to the $7{,}000$ evaluations required by direct gradient-free sampling over the $60$--$120~\mathrm{min}$ coupled transient, this reduces the required number of coupled 1D--3D simulations by nearly two orders of magnitude ($81$- to $86$-fold, or about $98.8\%$) and converts sequential MCMC calls into independent offline simulations that can be run in parallel. Second, because the surrogate model is exported as a differentiable JAX operator, the sampler can use exact gradients of the log posterior. A black-box coupled code admits only gradient-free updates, which mix slowly in correlated posteriors. With the gradients, Metropolis-adjusted MCLMC converges ($\Rhat\le1.006$, $\mathrm{ESS} = 560$--$2{,}000$ across four chains) in about one minute on a single workstation. It is noted that these figures represent an order-of-magnitude comparison rather than an exact benchmark of direct sampling.
\section{Conclusions}
\label{sec:conclusions}
In this paper, we developed a Bayesian IUQ framework for coupled 1D--3D models, in which the physical parameters of a system thermal-hydraulic code are calibrated directly against two-way coupled system--CFD transients. The framework rests on four elements, each of which removes one obstacle to calibrating a model whose single run takes weeks: design points generated from the posterior of the 1D system model, a PCA--GPR surrogate model of the full coupled trajectories, gradient-based posterior sampling with Metropolis-adjusted MCLMC, and coupled replays at posterior-representative states that verify the surrogate model and provide the 3D fields. The framework is non-intrusive: the coupled model enters only through its input parameters and output trajectories, and the design requires only the 1D system model that is already part of the coupling. It can therefore be applied to other STH--CFD couplings and to other components that require a 3D representation, such as plena, pools and heat exchangers. For the NACIE-UP fuel-pin simulator during a protected loss-of-flow transient, the calibration required $81$ coupled training transients and five verification replays. The main findings are:
\begin{enumerate}
  \item Generating the design points from the 1D posterior concentrates the coupled runs near the expected posterior. With this design, 81 coupled transients were sufficient to train a PCA--GPR surrogate model with cross-validated $Q^2\ge0.996$ for all temperature channels, which reproduces the full coupled replays at the posterior states to within $0.14$~K (RMS) in the loop temperatures.
  \item With the differentiable surrogate model, adjusted MCLMC can be applied to the coupled model: each MCMC evaluation takes $\sim 10^{-4}$~s (more than $10^{10}$-fold faster than a coupled run), and four chains converge ($\Rhat\le1.006$) in about one minute on a workstation. The framework requires $81$ coupled training transients and five posterior replays ($86$ independent runs), nearly two orders of magnitude ($81$- to $86$-fold, or about $98.8\%$) fewer than the $7{,}000$ evaluations of direct gradient-free sampling.
  \item Resolving the FPS in three dimensions shifts the posterior means of $f_R$ and $f_C$ by $6.6$ and $4.7$ standard deviations of the 1D posterior, with a nearly unchanged correlation structure, so that a narrow posterior obtained with one model structure does not bound the change in the inferred parameters caused by a different spatial resolution of a single component. The shift persists, at no less than $2.8$ and $2.1$ standard deviations, when the observation grid of the likelihood is thinned to $2$~min.
  \item The coupled model improves the prediction mainly during the trip and the flow coast-down, when the CFD exchange begins: between $59.5$ and $70$~min it reduces the mass-flow RMSE from $0.97$ to $0.53~\mathrm{kg\,s^{-1}}$. Over the whole test, it reduces the mass-flow RMSE by $44\%$ and the normalised discrepancy by $11\%$, and lowers the RMSE of the FPS outlet temperature, which is withheld from the calibration, from $6.47$ to $5.51~^\circ\mathrm{C}$. These improvements are retained when the two models are evaluated with the same parameters.
  \item The HX temperature errors are essentially unchanged ($\approx 9~^\circ\mathrm{C}$ in both models). Because the coupling replaces only the FPS, this points to the 1D representation of the HX as the main source of the remaining structural discrepancy; between $70$ and $120$~min, at a matched flow rate, both models overpredict the temperature drop across the HX by about $20$~K.
  \item Replays at posterior-representative states provide 3D information that is not available from section-averaged closures: sub-channel coolant temperature differences of $37$--$120$~K and a peak solid temperature $94$~K above the section-averaged coolant temperature near the heated-section exit, more than an order of magnitude larger than the differences between the 5\% and 95\% posterior-quantile states (at most $3.6$~K). Forty seconds after the trip, the section-averaged difference between these states near the heated-section exit ($0.1$~K) conceals local differences of opposite sign spanning about $1.6$~K.
\end{enumerate}
Two implications extend beyond the present test. First, parameters calibrated with a 1D representation of a component cannot be carried over to a coupled model without recalibration, because the change in representation moves the posterior by several of its standard deviations. Second, in this transient the benefit of resolving the FPS in three dimensions was concentrated in its fastest phase, so that calibration data covering such a phase are the most informative for a coupled model. The present likelihood treats the residuals on the $0.5$-min observation grid as independent in time, and the remaining HX temperature errors ($\approx 9~^\circ\mathrm{C}$) point to structural discrepancy in the 1D heat-exchanger model. A time-correlated discrepancy term and an improved HX representation are therefore the next steps, together with the application of the framework to further transients and reactor designs.

\section*{CRediT authorship contribution statement}
Zikang Yao: Writing -- original draft, Formal analysis, Methodology, Investigation, Visualization, Data curation, Software.
Eugene Yee: Supervision, Conceptualization, Writing -- review \& editing, Resources, Validation.
Fue-Sang Lien: Funding acquisition, Project administration, Supervision, Writing -- review \& editing.

\section*{Declaration of competing interest}
The authors declare that they have no known competing financial interests or personal relationships that could have appeared to influence the work reported in this paper.

\section*{Acknowledgments}
We acknowledge the support of the Natural Sciences and Engineering Research Council of Canada (NSERC) and the Canadian Nuclear Safety Commission (CNSC) [funding reference number ALLRP 580447-2022]. This research was enabled in part by support provided by the Digital Research Alliance of Canada (alliancecan.ca).

\section*{Data availability}
The authors do not have permission to share data.

\appendix
\section{Replays at the 10\% and 90\% posterior-quantile states}
\label{app:replay}
\begin{figure}[H]
\centering
\begin{subfigure}[t]{0.78\linewidth}
\centering
\includegraphics[width=\linewidth]{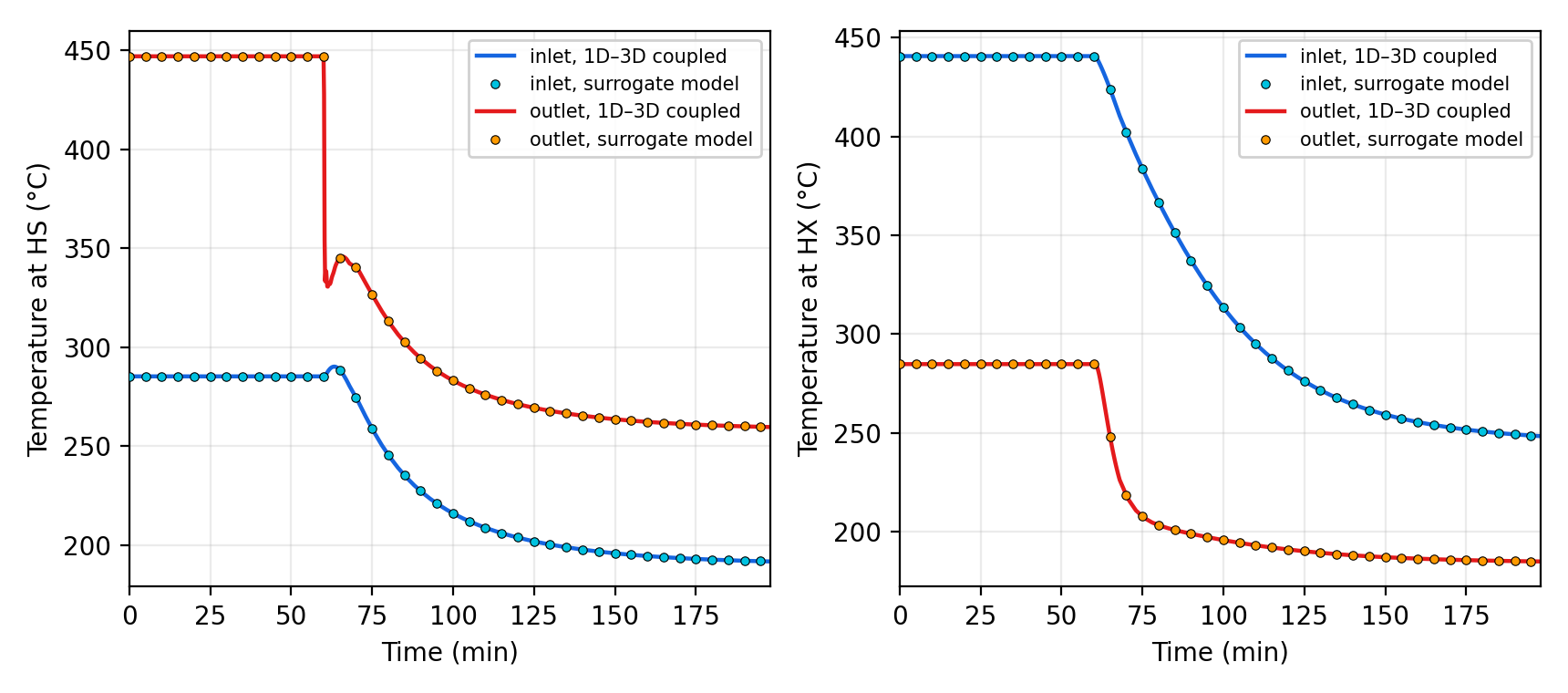}
\caption{10\% posterior quantile state (q10).}
\end{subfigure}

\vspace{1mm}
\begin{subfigure}[t]{0.78\linewidth}
\centering
\includegraphics[width=\linewidth]{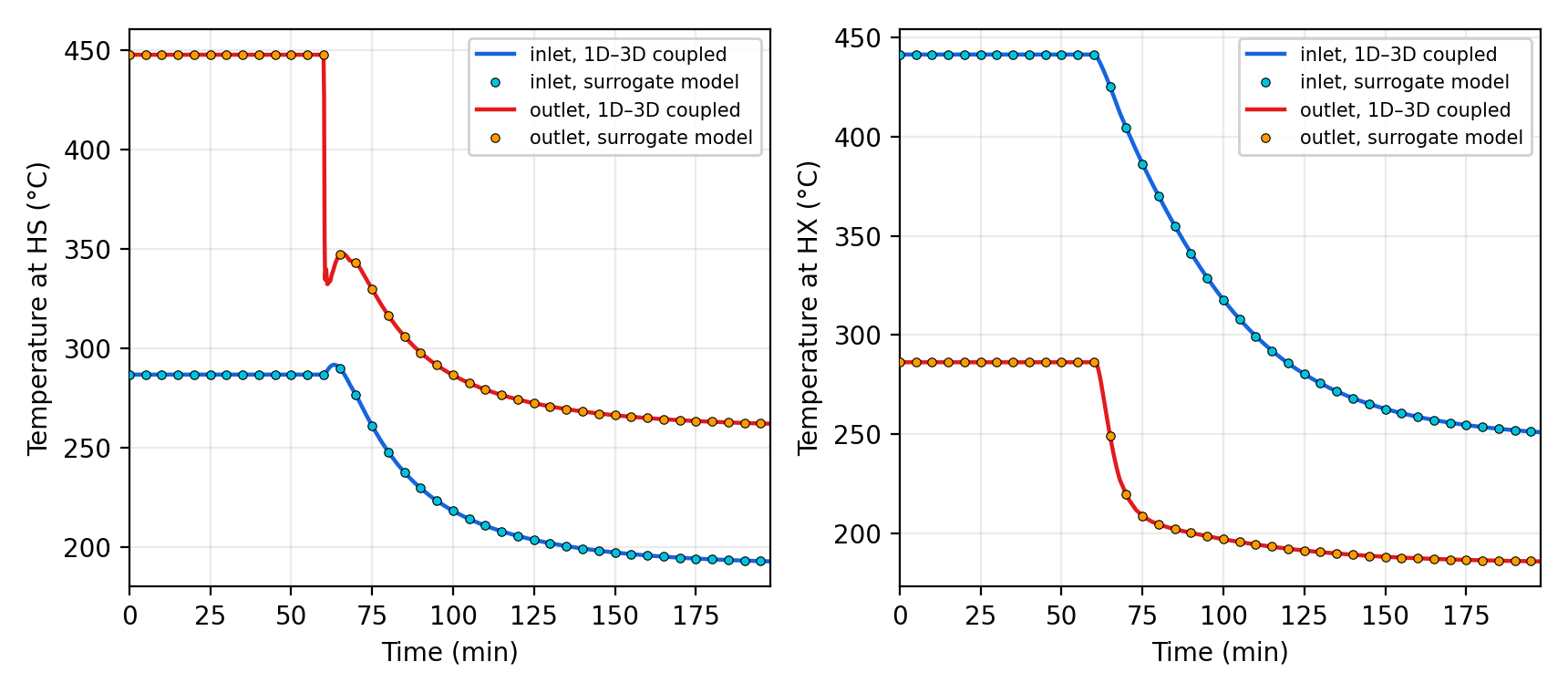}
\caption{90\% posterior quantile state (q90).}
\end{subfigure}
\caption{As Fig.~\ref{fig:replay_emulator}, for the 10\% and 90\% posterior-quantile states. In each panel, left: FPS inlet and outlet temperature; right: HX inlet and outlet temperature. Lines: Flownex SE record of the 1D--3D coupled run; dots: surrogate-model prediction at the same parameter point.}
\label{fig:replay_q10_q90}
\end{figure}

Figure~\ref{fig:replay_q10_q90} shows the comparison of Fig.~\ref{fig:replay_emulator} for the remaining two replays, at the 10\% and 90\% posterior-quantile states (q10 and q90). As for the other three replays, the coupled trajectories and the surrogate-model predictions agree to within the differences reported in Section~\ref{sec:res_3d}.

\bibliographystyle{elsarticle-num}
\bibliography{references2,references_new}

\end{document}